\documentclass[11pt]{article}

\usepackage[utf8]{inputenc}
\usepackage[T1]{fontenc}
\usepackage[english]{babel}
\usepackage{comment}
\usepackage[authoryear,round]{natbib}
\usepackage{geometry}
\usepackage{graphicx}
\usepackage{float}
\usepackage{placeins}   %
\newlength{\figwide}
\graphicspath{
  {data/20260528/}{data/20260528/comparaison/}
  {BATES/data/20260528/}{BATES/data/20260528/comparaison_bates/}
  {quintic/data/20260528/}{quintic/data/20260528/comparaison_quintic/}
  {../Mix/data/20260528/mix_eta/}
  {../Mix/data/20260528/additive_mix_eta_free/}
  {../Mix/data/20260528/additive_mix_sweep/}
  {../Mix/data/20260528/additive_mix/}
  {../Mix/data/20260528/hybrid_mopso_ls/}
  {../Mix/data/20260528/validation_vix/}
  {../Mix/data/multidate_mixture/}
  {../Mix/data/multidate_quintic/}
}

\usepackage{xcolor}
\usepackage[colorlinks=true, linkcolor=black, urlcolor=blue, citecolor=black]{hyperref}
\usepackage{tabularx}
\usepackage{booktabs}
\usepackage{multirow}
\usepackage{array}
\usepackage{amsmath}
\usepackage{amssymb}
\usepackage{amsthm}
\usepackage{tikz}
\usetikzlibrary{positioning, arrows.meta, shapes.geometric, fit, backgrounds, calc}
\usepackage{siunitx}
\DeclareMathOperator{\RMSE}{RMSE}

\newcommand{\RMSEspx}{\RMSE_{\text{SPX}}}
\newcommand{\RMSEvix}{\RMSE_{\text{VIX}}}

\newtheorem{theorem}{Theorem}

\newtheorem{proposition}{Proposition}

\newtheorem{assumption}{Assumption}
\theoremstyle{definition}

\newtheorem{remark}{Remark}

\newcommand{\E}{\mathbb{E}}
\newcommand{\Q}{\mathbb{Q}}
\newcommand{\R}{\mathbb{R}}

\newcommand{\vix}{\mathrm{VIX}}

\newcommand{\Pset}{\mathcal{P}^*}
\newcommand{\ND}{\operatorname{ND}}
\newcommand{\Prob}{\mathbb{P}}
\newcommand{\N}{\mathbb{N}}

\title{\textbf{Additive Mixtures for Fast S\&P~500/VIX Joint Calibration}}
\author{ Michele Azzone$^{1}$ \quad Jean-Baptiste Moulierac$^{1,2}$ \quad Gabriele Sbaiz$^{3}$\\[5pt]
\small $^{1}$Politecnico di Milano \quad $^{2}$ENSTA Paris \quad
$^{3}$University of Trieste}
\date{\today}

\let\oldsection\section
\renewcommand{\section}{\FloatBarrier\oldsection}
\let\oldsubsection\subsection
\renewcommand{\subsection}{\FloatBarrier\oldsubsection}

\begin{document}
\maketitle

\begin{abstract}
We propose a new approach to the joint calibration of S\&P~500 and VIX options based on
time-inhomogeneous mixtures of L\'evy increments. The log-price is modeled as an additive
process whose increments, defined on the S\&P~500 and VIX maturity dates, are mixtures of infinitely divisible random variables. The framework is general, and we show results for mixtures of normal inverse Gaussian (NIG) and Carr--Geman--Madan--Yor (CGMY) random variables. Both S\&P~500 and VIX
options are priced in closed form, so the model calibrates very quickly. On market data,
the additive NIG and CGMY mixtures fit both smiles better than comparable benchmarks (Heston,
Bates and the quintic Ornstein--Uhlenbeck model) and are also faster: compared with the quintic
model, they reduce the overall calibration error by 25--50\% and the VIX error by about 60\%,
while calibrating more than ten times faster. The model performs well even when the mixture
acts on a single parameter, and the calibrated law of the mixed parameter remains stable
across consecutive trading days.
\end{abstract}



\section{Introduction}
\label{sec:intro}

Pricing options on the S\&P~500 (SPX) and on its volatility
index VIX with a single, consistent model is a long-standing challenge: the model should
reproduce the steep negative skew of equity options and, simultaneously, the upward-sloping
smile of VIX options. One-factor diffusions cannot do both, and the vol-of-vol that the VIX
smile requires is incompatible with the SPX skew at short maturities. Since VIX options began trading in 2006, a substantial amount of literature has approached this puzzle from various angles. 

To the best of our knowledge, no mainstream investment bank currently offers structured products combining VIX and SPX options, nor are such certificates available in public markets. This is surprising because combining SPX and VIX can be very attractive for investors, since the VIX acts as a natural hedge of the spot market. While a lack of market demand might partially explain this, we think that the primary reason is the absence of a tractable model, mature enough for industry adoption. Most existing frameworks are computationally expensive to implement and would struggle in real-world applications \citep{AbiJaber2023}.
In this paper, we address this open problem by introducing two novel and simple time-inhomogeneous models that achieve excellent and very fast joint calibration. The proposed framework is general: the log-price is an additive process whose increments are mixtures of infinitely divisible random variables. We show results for two instances, termed the additive NIG and CGMY mixtures, in which every increment is a mixture of normal inverse Gaussian (NIG) and Carr--Geman--Madan--Yor (CGMY) random variables, respectively. They are discrete-time processes defined explicitly on the dates for which SPX and VIX maturities are available.

The literature on joint calibration is vast and is growing very fast. \citet{Guyon2020} clearly states the joint calibration problem for the first time. He uses martingale optimal transport to prove that a joint, arbitrage-free model for the SPX and the VIX exists, and he builds a non-parametric version. To find this non-parametric joint distribution, he extends the Sinkhorn algorithm. His approach estimates integrals with Gaussian quadrature and finds roots using one-dimensional Newton's method. 

For parametric models, \citet{cont2013consistent} made an early attempt using a continuous-time stochastic volatility model with jumps. They found semi-closed-form prices for VIX options but still relied on Monte Carlo methods to price SPX options. 

Rough volatility models fit the SPX skew well and match historical volatility data, but they struggle with the short-term VIX smile. The quadratic rough Heston model \citep{GatheralJR2020} was the first rough model to fit both surfaces well. Another extension of rough models that presents a very good joint calibration is the rough Hawkes Heston model in \citet{bondi2024rough}.

However, pricing options in both markets using rough volatility models is computationally expensive. In the rough Heston case one should solve the fractional Riccati equation to find the characteristic function. Because standard calibration is often too slow, alternative methods like neural networks are needed \citep{baschetti2024deep}. 
Another approach that calibrates well and captures market behaviors, like the path-dependency of volatility, is the model by \citet{guyon2023volatility}. However, pricing options, especially for the VIX, remains too slow in practice and requires deep learning calibration methods \citep{gazzani2025pricing}.

\citet{AbiJaber2023,abi2025joint}  highlight that existing joint calibration solutions are difficult to implement and require advanced numerical methods. Motivated by this, they introduce the quintic Ornstein--Uhlenbeck (OU) model. This model achieves an excellent joint fit using only six parameters and a tractable polynomial variance. While pricing VIX options is very fast, SPX options still require Monte Carlo simulations.

Another fast alternative for joint calibration is the randomized-affine (RAnD) framework \citep{zaugg2025volatility,Grzelak2026}. These works use a mixture model, replacing a fixed parameter of a time-homogeneous model with a random one that follows a parametric distribution. In this setup, VIX and SPX option prices are computed as a discrete mixture using Gaussian quadrature on the randomizer. This is the closest approach to the one we introduce in this paper.

Our models build upon the class of additive processes, i.e.\ processes with independent but
non-stationary increments \citep{ken1999levy}. In equity markets, additive processes have
proved to be a parsimonious and tractable alternative to stochastic volatility models.
\citet{AzzoneBaviera2022} introduce the additive normal tempered stable processes and show
that, with few parameters, they calibrate the whole implied volatility surface of equity
options and display a power-law scaling of their parameters with time-to-maturity.
\citet{MadanWang2020} build additive processes with bilateral gamma marginals, while
\citet{CarrTorricelli2021} and \citet{AzzoneTorricelli2025} construct additive processes with
logistic-type marginals that yield explicit option prices. The short-time behavior of the
implied volatility generated by additive normal tempered stable processes is studied in
\citet{AzzoneBaviera2024short}, and an efficient Monte Carlo scheme for path-dependent derivatives is
proposed in \citet{AzzoneBaviera2023MC}. However, when the log-price is a standard additive
process, its future increments are independent of the information available at the VIX
fixing date: the VIX is deterministic and the VIX smile cannot be reproduced. In this paper,
we keep the additive structure, and the tractability it brings, and recover a random VIX by
mixing the law of the increments.

Almost all of the joint calibration literature measures success by
{fit quality}, how tightly the calibrated model sits inside the bid--ask spread, or by looking at empirical stylized facts of market data. Very
little is said about the cost of obtaining that fit. A model that fits perfectly but takes hours to
calibrate, or that only converges from a hand-tuned initial point, is of limited practical use if a trading desk wants to structure and hedge SPX/VIX derivatives.
The premise of this paper is that the computational cost and the training procedure of the model deserve the same scrutiny
as the model itself.
The training procedure is particularly relevant here because, unlike standard calibration problems on a single volatility surface, we are simultaneously optimizing the calibration error across SPX options, VIX futures, and VIX options. This constitutes a three-objective optimization problem \citep[see][for a definition of multi-objective problems]{agarwal2017portfolio}.

Consequently, we evaluate various optimization approaches to ensure a fair comparison among the models. The standard approach in the literature \citep{abi2025joint} is to sum the errors using suitable weights and minimize the resulting single-objective problem. We implement this using two distinct solvers: a gradient-free Nelder--Mead simplex method \citep{olsson1975nelder} and a least-squares algorithm based on a trust-region reflective Levenberg--Marquardt scheme \citep{Marquardt1963}.

An alternative approach is to find the Pareto front of optimal solutions across the three objectives. To this end, we consider two gradient-free methods: multi-objective particle swarm optimization \citep[MOPSO;][]{Coello2004} and the multi-objective evolutionary algorithm based on decomposition \citep[MOEA/D;][]{Zhang2007}. We also evaluate a gradient-descent method, LibMOON, and a novel hybrid approach obtained by applying a least-squares algorithm to the optimal points on the MOPSO Pareto front. 

Our paper makes three main contributions. First, we introduce a general framework for joint SPX/VIX calibration: a discrete-time additive process wherein every increment is a convex combination of conditional infinitely divisible random variables. We prove its martingale property under an explicit filtration and derive explicit pricing formulas for SPX options, VIX options, and VIX futures. As two instances of the framework, we consider the additive NIG and CGMY mixtures. Second, we calibrate the proposed models on a market dataset. They achieve excellent calibration accuracy and are computationally highly efficient. %
Finally, we compare their calibration performance against three benchmark models (Heston, Bates, and quintic OU) using various optimizers, showing that the additive mixtures attain a joint fit competitive with the quintic OU benchmark at a small fraction of its computational cost.

The rest of the paper is organized as follows. 
Section~\ref{sec:models} presents the models, the Heston, Bates and quintic benchmarks and
the new additive mixtures.
Section~\ref{sec:problem} fixes the data, the three calibration objectives and the
optimizers. Section~\ref{sec:results} reports the optimizer comparison on the benchmarks
and the calibration of the mixtures. 
Section~\ref{sec:conclusion}
concludes. The appendices collect proofs and additional results. Appendix~\ref{appendix_A} proves the asymptotic convergence of MOPSO to the Pareto front. Appendix~\ref{appendix_B} compares the multi-objective solvers. Appendix~\ref{appendix_NIG} repeats for the NIG mixture the analysis of Section~\ref{sec:mixture_calib}. Appendix~\ref{appendix_multimat} extends the model to three SPX and two VIX maturities. Appendix~\ref{appendix_parametric} replaces the non-parametric mixture with parametric laws for the mixing variable.

\section{Models}
\label{sec:models}
In this section, we discuss the three benchmarks and the new additive mixtures. We report pricing formulas for the additive mixtures and discuss their martingality.
Throughout the paper, we use the log-contract definition of the VIX \citep[see e.g.,][]{Grzelak2026}
\begin{equation}
\vix_{T_1}^2 \;=\; 100^2 \times \frac{-2}{\tau}\, \E_{T_1}\!\left[\log \frac{S_{T_1+\tau}}{S_{T_1}}\right],
\qquad \tau = T_2-T_1 ,
\label{eq:vixdef}
\end{equation}
where $S_t$ is the SPX spot price and $T_1$ is the time at which the VIX is computed. The VIX at time $T_1$ is computed using options expiring at $T_2$. Usually, these options have time-to-maturity of around $30$ days.
 Under every model considered,
the expected value in \eqref{eq:vixdef} is available in closed (or semi-closed) form, so VIX
options are priced without nested simulation.

\subsection{Benchmark models}
\label{sec:benchmodels}
We compare our approach against three established models spanning the affine and polynomial families. The \emph{Heston} model \citep{Heston1993} is the classical square-root stochastic volatility diffusion, where its European options are priced in closed form via Fourier inversion \citep{Lewis2000}. The \emph{Bates} model \citep{Bates1996} introduces log-normal spot jumps to the Heston dynamics, generating a steeper short-maturity SPX skew. Because both Heston and Bates are affine models, their pricing is highly efficient. However, their VIX smiles are essentially flat, which is a well-documented limitation that we quantify in Section~\ref{sec:results}. For both models, options and futures  on the VIX are priced via Fourier inversion. The Bates model log-price $X_t$ is governed by the following stochastic differential equation \citep[SDE;][]{cont2003financial}:

\[
\left\{
\begin{aligned}
	dX_t &= \left(-\tfrac{1}{2}V_t - \hat{\beta}\right) dt + \sqrt{V_t}\, dW_t + dJ_t, \\
	dV_t &= \kappa_V (\bar V - V_t)\, dt + \theta\sqrt{V_t}\, d\hat{Z}_t,
\end{aligned}
\right.
\]
with initial conditions $V_0 = v>0$ and $X_0 = 0$. Here, $X_t$ denotes the log-price process and $V_t$ its instantaneous variance, $W_t$ and $\hat{Z}_t$ are standard Brownian motions with correlation $\rho \in [-1,1]$. $J_t$ is a compound Poisson process  independent of the Brownian motions with intensity $\lambda\geq 0$ and normal jump distributions with mean $\mu_J\in \mathbb{R}$ and variance $\sigma_J^2>0$. $\kappa_V>0$ is the speed of mean reversion, $\bar V>0$ is the long-term mean of the variance, and $\theta>0$ is the volatility of volatility. Finally, the constant
\[
\hat{\beta} = \lambda\left(e^{\mu_J + \frac{1}{2}\sigma_J^2} - 1\right)
\]
compensates the jumps and ensures that $e^{X_t}$ is a martingale.

Since the jump component is independent of the diffusive part, the conditional characteristic function of $X_T$ factorizes into the characteristic function of the Heston model and that of the compensated jump component. For $u \in \mathbb{R}$ and $0 \le t \le T$, one has
\begin{multline} \label{eq:char_bates}
\mathbb{E}\left[e^{iuX_T}\,\middle|\,\mathcal{F}_t\right] = \exp\bigl(C(T-t) + V_t\, D(T-t) + iuX_t\bigr) \\
\cdot \exp\Bigl( \lambda(T-t) \Bigl[ e^{iu\mu_J - \frac{1}{2}u^2\sigma_J^2} - 1 - iu \bigl( e^{\mu_J + \frac{1}{2}\sigma_J^2} - 1 \bigr) \Bigr] \Bigr),
\end{multline}
where $i$ denotes the imaginary unit, $T$ is the time horizon (maturity), $(\mathcal{F}_t)_{t\geq 0}$ is the filtration generated by $W$, $\hat{Z}$ and $J$, and, for $s = T-t \geq 0$,
\[
D(s)=-\frac{u^2+iu}{\gamma \coth(\gamma s/2)+\kappa_V-i\rho \theta u}, \qquad \gamma:=\sqrt{\theta^2 (u^2+iu)+(\kappa_V-i\rho \theta u)^2 },
\]
\[
C(s)=\frac{\kappa_V\bar V (\kappa_V-i\rho\theta u)}{\theta^2}\, s-\frac{2 \kappa_V \bar V}{\theta^2}\log\left(\cosh(\gamma s/2)+\frac{\kappa_V-i\rho\theta u}{\gamma}\sinh(\gamma s/2)\right),
\]
with $D(0) = C(0) = 0$.

The VIX distribution for Bates (Heston is a subcase) is available e.g. in \citet{zhu2012analytical}. To price a VIX derivative at time $t$ with maturity $T$, we must compute the expected value of its future payoff. While the current variance $V_t$ is known at time $t$, the payoff depends on the future variance $V_{T_1}$, where $T_1$ denotes the VIX fixing date. Pricing therefore requires integrating the payoff against the transition density of $V_{T_1}$ conditional on $V_t$.

Under the Bates model, the variance process $V_t$ follows Cox--Ingersoll--Ross dynamics. Consequently, the conditional distribution of $V_{T_1}$ given $V_t$ is a scaled non-central chi-squared distribution. The explicit transition probability density function is given by:
\begin{equation}
    p(V_{T_1} | V_t) = c e^{-u - v} \left(\frac{v}{u}\right)^{q/2} I_q(2\sqrt{uv}) \label{eq:pdf_bates_vol}
\end{equation}
where $I_q(\cdot)$ is the modified Bessel function of the first kind of order $q$, and the parameters are defined as:
\[
\begin{cases}
    c &= \frac{2\kappa_V}{\theta^2 (1 - e^{-\kappa_V({T_1}-t)})} \\
    u &= c V_t e^{-\kappa_V(T_1-t)} \\
    v &= c\, V_{T_1} \\
    q &= \frac{2\kappa_V\bar V}{\theta^2} - 1 \, .
\end{cases}
\]
Moreover, the squared VIX is expressed as a linear function of the instantaneous variance $V_t$:
\begin{equation}
    \text{VIX}_t^2 = (a V_t + b) \times 100^2 \label{eq:Vix_formula_vol}
\end{equation}
where the coefficients are given by:
\[
\begin{cases}
    a &= \frac{1 - e^{-\kappa_V {\tau}}}{\kappa_V {\tau}} \\
    b &= \bar V (1 - a) + 2\lambda \left( e^{\mu_J + \frac{1}{2}\sigma_J^2} - 1 - \mu_J \right)
\end{cases}
\]
with ${\tau} = T_2-T_1$ and $\lambda$ representing the compound Poisson jump intensity. The prices of VIX options and futures are then computed by numerical quadrature over this exact density.

The \emph{quintic OU} model of \citet{AbiJaber2023} defines the instantaneous volatility as a quintic polynomial of a Gaussian OU factor.

The dynamics of the log-price $X$, with no interest nor dividends, is given by:
\[
\begin{aligned}
    dX_t &= -\frac{1}{2}\sigma_t^2 dt + \sigma_t dW_t, \\
    \sigma_t &= \sqrt{\xi_0(t)}\,\frac{p(Y_t)}{\sqrt{\mathbb{E}[p(Y_t)^2]}}, \quad p(x) = \alpha_0 + \alpha_1x + \alpha_3x^3 + \alpha_5x^5, \\
    Y_t &= \varepsilon^{H-1/2} \int_0^t e^{-(1/2-H)\varepsilon^{-1} (t-s)} d\hat{Z}_s,
\end{aligned}
\]
where $W_t$ and $\hat{Z}_t$ are standard Brownian motions with correlation $\rho \in [-1, 1]$. The model features non-negative coefficients $\alpha_0, \alpha_1, \alpha_3, \alpha_5 \ge 0$, with $\varepsilon > 0$ and $H \in (-\infty, 1/2]$. The normalization by $\mathbb{E}[p(Y_t)^2]$ ensures $\mathbb{E}[\sigma_t^2]=\xi_0(t)$, so that the model is consistent with the initial forward variance curve $\xi_0$. Following \citet{AbiJaber2023}, we fix $\varepsilon = 1/52$ and use the parametric forward variance curve
\[
\xi_0(t) = a\,e^{-bt} + c\,\bigl(1-e^{-bt}\bigr), \qquad a, c > 0, \quad b > 0,
\]
where $a$ is the initial level, $c$ the long-term level and $b$ the speed at which the curve moves from one to the other. The calibrated parameters are therefore nine: $\alpha_0, \alpha_1, \alpha_3, \alpha_5, \rho, H$ and $a, b, c$.

The model fits the joint SPX/VIX smile remarkably well with a tractable polynomial VIX.
In particular, they prove that the squared VIX is a polynomial of degree 10 in $Y_T$, which we denote by $h(Y_T)$:
\begin{equation}
    h(Y_T) = \frac{1}{\tau} \sum_{i=0}^{10} \beta_i Y_{T_1}^i,
\label{eq:quintic_vix_formula}
\end{equation}
where the coefficients $\beta_i$ are given by:
\begin{equation} \label{eq:quintic_beta}
    \beta_i = \sum_{k=i}^{10} (\alpha * \alpha)_k \binom{k}{i} \int_{T_1}^{T_1+\tau} g(u) \mathbb{E}\left[(G_{T_1}^u)^{k-i}\right] e^{-(1/2-H)\varepsilon^{-1}(u-{T_1})i} du 
\end{equation}

where $(\alpha * \alpha)_k$ is the $k$-th coefficient of the squared polynomial $p(x)^2$, $g(u) = \frac{\xi_0(u)}{\mathbb{E}[p(Y_u)^2]}$ and  $\mathbb{E}[G_{T_1}^u] = 0$ and  $\text{Var}(G_{T_1}^u) = \varepsilon^{2H-1} \int_{T_1}^u e^{-2(1/2-H)\varepsilon^{-1}(u-s)} ds$.

Since $\mathrm{VIX}_{T_1} = \sqrt{h(Y_{T_1})}$ and $Y_{T_1}$ is a centered Gaussian random variable with standard deviation $\sigma_{Y_{T_1}}$, the price of a VIX derivative with payoff function $\Phi$ can be computed directly by integrating against the standard Gaussian density:
\begin{equation}
    \mathbb{E}\left[\Phi(\mathrm{VIX}_{T_1})\right] = \frac{1}{\sqrt{2\pi}} \int_{\mathbb{R}} \Phi\left(\sqrt{h\left(\sigma_{Y_{T_1}} x\right)}\right) e^{-x^2/2} \, dx. \label{eq:quinti_VIX_price}
\end{equation}

However, SPX options are priced via a Euler Monte Carlo scheme on the spot conditional on the exactly simulated paths of the variance, rendering calibration computationally expensive. Despite this, to the best of our knowledge, the quintic OU remains the most computationally efficient model capable of achieving a high-quality joint calibration. Consequently, it is the natural benchmark when proposing an efficient model for this problem. 

\subsection{The additive mixture}
\label{sec:mixture}

We model the log-price over the two-maturity window as an \emph{additive} (time-inhomogeneous, independent-increment) process whose law is a mixture of $N$ components. This modeling framework is developed for the joint calibration of two SPX maturities and the corresponding VIX maturity, but it can be easily extended to the general case of $M$ maturities. We construct the process by separately modeling the independent increments corresponding to $T_1$ and $T_2$.  In Appendix~\ref{appendix_multimat}, we explain how to generalize the framework to $M$ maturities and present calibration results for $M=3$.

Let $(\Omega, \mathcal{F}, \Q)$ be a probability space. We build the mixture using only random variables on this space with infinitely divisible distributions \citep{ken1999levy}  that satisfy the martingality properties (i.e.\ the exponential moment is one). This assumption can be relaxed, but it is analytically convenient because it guarantees the existence of a characteristic function representation.  We model the log-price at $T_1$, denoted by $X_{T_1}$, as a random variable with  characteristic function $\Psi_1(u;a)$,  where $u$ is the transform variable and $a$ is a vector of parameters.

We then construct the process at $T_2$, denoted by $X_{T_2}$, via \emph{independent increments}, making it additive by construction, and we introduce a discrete random variable $\vartheta$, the mixing variable, independent of $X_{T_1}$, such that
\begin{equation}
\Q[\vartheta = i] = w_i, \qquad w_i \ge 0, \qquad \sum_{i=1}^{N} w_i = 1.
\label{eq:weights}
\end{equation}
Conditional on regime $i$, the increment over $[T_1,T_2]$ is an infinitely divisible random variable $\Delta X^{(i)}$ with its own parameter vector $a^{(i)}$ and characteristic function $\Psi^{(i)}_\Delta(u;a^{(i)})$. We ask that $\Delta X^{(i)}$ is independent of the pair $(X_{T_1},\vartheta)$. Specifically,
\begin{equation}
X_{T_2}^{(i)} = X_{T_1} + \Delta X^{(i)}, \qquad
\Psi_{T_2}^{(i)}(u;a,a^{(i)}) = \Psi_1(u;a)\,\Psi_\Delta^{(i)}(u;a^{(i)}).
\label{eq:opt3}
\end{equation}
The characteristic function is given by the product in \eqref{eq:opt3} because $X_{T_1}$ and $\Delta X^{(i)}$ are independent, meaning that their cumulants are additive: $\kappa_n(X_{T_2}^{(i)}) = \kappa_n(X_{T_1}) + \kappa_n(\Delta X^{(i)})$. The drift of each increment is uniquely determined by the martingale normalization condition, which requires setting $\Psi_\Delta^{(i)}(-i;a^{(i)})=1$ and $\Psi_1(-i;a)=1$. Consequently, the product satisfies $\Psi_{T_2}^{(i)}(-i)=1$. 

The unconditional characteristic function of $X_{T_2}$ is the convex combination
\begin{equation}
\Psi_{T_2}(u) = \sum_{i=1}^{N} w_i\, \Psi_{T_2}^{(i)}(u).
\label{eq:mixchf}
\end{equation}
We evaluate derivatives by considering a discrete-time filtration $\mathbb{F} = \{\mathcal{F}_0, \mathcal{F}_{T_1}, \mathcal{F}_{T_2}\}$ on $(\Omega, \mathcal{F}, \Q)$, where $\mathcal{F}_0 = \sigma(S_0)$, $\mathcal{F}_{T_1} = \sigma(S_0, X_{T_1}, \vartheta)$, and $\mathcal{F}_{T_2} = \sigma(S_0, X_{T_1}, X_{T_2}, \vartheta)$.

Without loss of generality, we define the asset price process as $S_{T_k} = S_0 \exp(X_{T_k})$ for $k \in \{1, 2\}$, with $X_0 = 0$.

The choice of this specific filtration $\mathbb{F}$ is inspired by the flow of information available to the market and the progressive resolution of uncertainty over time. At the initial time $t=0$, represented by $\mathcal{F}_0$, the only certain information is the initial price $S_0$. At this point, the specific distribution of the future increment between $T_1$ and $T_2$ is undetermined. Viewed from today, it appears solely as an unconditional mixture, reflecting the intrinsic uncertainty regarding the future market regime (such as, for example, the uncertainty surrounding {forward} volatility). However, by including the mixing variable $\vartheta$ in the $\sigma$-algebra $\mathcal{F}_{T_1} = \sigma(S_0, X_{T_1}, \vartheta)$, we explicitly assume that, upon reaching the first maturity $T_1$, not only is the log-price level $X_{T_1}$ observed, but the latent market regime is also revealed. From a financial perspective, this means that at time $T_1$ the structural uncertainty dissolves: the market learns exactly which specific distribution $\Delta X^{(i)}$ will drive the price process over the interval $[T_1, T_2]$.

European SPX option prices with time-to-maturity $T$  follow from the Lewis formula \citep{Lewis2000}:
\begin{equation}
C(K,T)=\mathbb{E}[(S_T-K)^+|\mathcal{F}_0 ] = S_0 - \frac{\sqrt{S_0 K}}{2\pi}\int_{-\infty}^{\infty}
  e^{iu\ln(S_0/K)}\,\frac{\Psi_T\!\big(u-\tfrac{i}{2}\big)}{u^2+\tfrac14}\,du ,
\label{eq:lewis}
\end{equation}
where, consistently with the martingale assumption $\E[e^{X_T}]=1$, we take zero interest rates.

To price a VIX derivative under this framework, we have to evaluate the VIX index at time $T_1$ and then compute the expected payoff at time $t=0$. 

By definition, the squared VIX index over the window $[T_1, T_2]$ (with length $\tau = T_2 - T_1$) is the annualized expected forward log-return under the risk-neutral measure $\Q$, conditional on the information available at $T_1$:
\begin{equation}
\text{VIX}_{T_1}^2 = -\frac{2}{\tau} \, \E\left[ \ln\left(\frac{S_{T_2}}{S_{T_1}}\right) \;\middle|\; \mathcal{F}_{T_1} \right].
\label{eq:vix_conditional}
\end{equation}

Under our additive model, the log-return over the window is exactly the independent increment:
\begin{equation*}
\ln\left(\frac{S_{T_2}}{S_{T_1}}\right) = X_{T_2} - X_{T_1} .
\end{equation*}

Here, the choice of the filtration $\mathcal{F}_{T_1} = \sigma(S_0, X_{T_1}, \vartheta)$ plays a crucial role. Because the mixing variable $\vartheta$ is $\mathcal{F}_{T_1}$-measurable, the latent regime is fully revealed and known at time $T_1$. Furthermore, the future increment $\Delta X^{(i)}$ is, by construction, independent of $\mathcal{F}_{T_1}$ for any fixed regime $i$. 

This allows us to compute the conditional expected value of the log-return by replacing the random regime $\vartheta$ with its realized state $i$, reducing the conditional expectation to the unconditional expectation of the specific component:
\begin{align}
\E\left[ \ln\left(\frac{S_{T_2}}{S_{T_1}}\right) \;\middle|\; \mathcal{F}_{T_1} \right] 
&= \E\Big[  X_{T_2} - X_{T_1} \;\Big|\; \mathcal{F}_{T_1} \Big] \nonumber \\
&= \sum_{i=1}^N \mathbb{I}_{\{\vartheta = i\}} \, \E\Big[ \Delta X^{(i)} \Big].
\label{eq:cond_log_return}
\end{align}

Substituting \eqref{eq:cond_log_return} into \eqref{eq:vix_conditional}, we find that the VIX index at $T_1$ is a discrete random variable that takes the value $\theta_i$ when regime $i$ realizes:
\begin{equation}
\text{VIX}_{T_1} = \sum_{i=1}^N \mathbb{I}_{\{\vartheta = i\}} \, \theta_i, \qquad \text{where} \quad \theta_i = 100\sqrt{-\frac{2}{\tau}\,\E\big[\Delta X^{(i)}\big]}.
\end{equation}
Notice that by the martingale condition $\E\big[\Delta X^{(i)}\big]<0$ the radicand is positive.
Finally, to price a VIX derivative with payoff function $\Phi(\text{VIX}_{T_1})$ evaluated at time $t=0$, we take the expectation conditional on $\mathcal{F}_0 = \sigma(S_0)$. Because $\mathcal{F}_0$ contains no information about the mixing variable $\vartheta$, we compute the expectation by integrating over the unconditional probabilities of the regimes, $\Q[\vartheta = i] = w_i$:
\begin{align}
\E\big[\Phi(\text{VIX}_{T_1}) \mid \mathcal{F}_0\big] 
&= \E\left[ \Phi\left( \sum_{i=1}^N \mathbb{I}_{\{\vartheta = i\}} \, \theta_i \right) \;\middle|\; \mathcal{F}_0 \right] \nonumber \\
&= \sum_{i=1}^N \E\big[ \mathbb{I}_{\{\vartheta = i\}} \mid \mathcal{F}_0 \big] \, \Phi(\theta_i) \nonumber \\
&= \sum_{i=1}^N w_i \, \Phi(\theta_i).
\label{eq:vix_derivative_price}
\end{align}

The mixture VIX futures and options are then evaluated as the weighted combinations:
\begin{equation}
F_{\vix} = \sum_{i=1}^{N} w_i\,\theta_i, \qquad
C_{\vix}(K) =  \sum_{i=1}^{N} w_i\,(\theta_i - K)^+.
\label{eq:vixmix}
\end{equation}
These weighted pricing formulas, where options are priced as convex combinations over the parameter realizations, are consistent with the RAnD framework of \citet{Grzelak2026}.

However, we have to make an important distinction. In the  \citet{Grzelak2026} framework the ${w_i}$ are
{fixed} by Gaussian quadrature on the moments of the parametric randomizer. The  mixture used here is  tractable even
when the ${w_i}$ are {calibrated freely}. Our proposed framework therefore also generalizes the RAnD construction by treating ${w_i}$ as free calibration parameters.
Section~\ref{sec:mixture_calib} shows that calibrating the weights improves on the RAnD construction with a log-normal law, and Appendix~\ref{appendix_parametric} compares the non-parametric mixture with a wider set of parametric laws, showing that a fully parametric randomization can attain a comparable, and even better, accuracy when more complex distributions with a large number of nodes are considered.

We now make precise the sense in which the mixture price is arbitrage-free.

\begin{proposition}\label{thm:mart}
Let $(\Omega, \mathcal{F}, \Q)$ be a probability space equipped with the discrete-time filtration $\mathbb{F} = \{\mathcal{F}_0, \mathcal{F}_{T_1}, \mathcal{F}_{T_2}\}$, where $\mathcal{F}_0 = \sigma(S_0)$, $\mathcal{F}_{T_1} = \sigma(S_0, X_{T_1}, \vartheta)$, and $\mathcal{F}_{T_2} = \sigma(S_0, X_{T_1}, X_{T_2}, \vartheta)$. Define the asset price process as $S_{T_k} = S_0 \exp(X_{T_k})$ for $k \in \{1, 2\}$, with $X_0 = 0$. Under the martingale normalization conditions $\Psi_1(-i;a)=1$ and $\Psi_\Delta^{(i)}(-i;a^{(i)})=1$ for all $i \in \{1, \dots, N\}$, the discrete-time process $\{S_0, S_{T_1}, S_{T_2}\}$ is an $\mathbb{F}$-martingale under $\Q$.
\end{proposition}

\begin{proof}
To prove that $\{S_0, S_{T_1}, S_{T_2}\}$ is an $\mathbb{F}$-martingale, we have to show that it is adapted, integrable, and satisfies the martingale property $\E[S_{T_k} \mid \mathcal{F}_{T_{k-1}}] = S_{T_{k-1}}$ for $k \in \{1,2\}$.

Adaptedness follows directly from the definition of the filtration $\mathbb{F}$. Integrability is guaranteed by the assumption that the exponential moments of the infinitely divisible distributions are finite and strictly equal to one. 

For the first step over the interval $[0, T_1]$, we evaluate the conditional expectation of $S_{T_1}$ given $\mathcal{F}_0$. Since $\mathcal{F}_0 = \sigma(S_0)$ contains no information about future randomness and $S_0$ is known, we have:
\begin{align*}
\E[S_{T_1} \mid \mathcal{F}_0] &= \E[S_0 e^{X_{T_1}}] \\
&= S_0 \, \E[e^{X_{T_1}}] \\
&= S_0 \, \Psi_1(-i;a).
\end{align*}
By the martingale normalization condition $\Psi_1(-i;a)=1$, it follows that $\E[S_{T_1} \mid \mathcal{F}_0] = S_0$.

For the second step over the interval $[T_1, T_2]$, we consider the conditional expectation of $S_{T_2}$ given $\mathcal{F}_{T_1}$. By the construction of the additive process, $X_{T_2} = X_{T_1} + \Delta X^{(\vartheta)}$. Thus:
\begin{align*}
\E[S_{T_2} \mid \mathcal{F}_{T_1}] &= \E\left[S_0 \exp\left(X_{T_1} + \Delta X^{(\vartheta)}\right) \mid \mathcal{F}_{T_1}\right].
\end{align*}
Because both the log-price $X_{T_1}$ and the mixing variable $\vartheta$ are $\mathcal{F}_{T_1}$-measurable, the term $S_0 \exp(X_{T_1}) = S_{T_1}$ is known at time $T_1$ and can be factored out of the conditional expectation:
\begin{align*}
\E[S_{T_2} \mid \mathcal{F}_{T_1}] &= S_{T_1} \, \E\left[\exp\left(\Delta X^{(\vartheta)}\right) \mid \mathcal{F}_{T_1}\right].
\end{align*}
Given that the increment $\Delta X^{(i)}$ is independent of $(X_{T_1},\vartheta)$, and hence of $\mathcal{F}_{T_1}$, the conditional expectation depends entirely on the realized regime $i$ of the mixing variable $\vartheta$, which is already known under $\mathcal{F}_{T_1}$:
\begin{align*}
\E\left[\exp\left(\Delta X^{(\vartheta)}\right) \mid \mathcal{F}_{T_1}\right] &= \sum_{i=1}^N \mathbb{I}_{\{\vartheta = i\}} \, \E\left[\exp\left(\Delta X^{(i)}\right)\right] \\
&= \sum_{i=1}^N \mathbb{I}_{\{\vartheta = i\}} \, \Psi_\Delta^{(i)}(-i;a^{(i)}).
\end{align*}
Applying the regime-specific martingale normalization condition $\Psi_\Delta^{(i)}(-i;a^{(i)})=1$ for all components $i$, we obtain:
\begin{align*}
\E\left[\exp\left(\Delta X^{(\vartheta)}\right) \mid \mathcal{F}_{T_1}\right] &= \sum_{i=1}^N \mathbb{I}_{\{\vartheta = i\}} (1) = 1.
\end{align*}
Substituting this back yields:
\begin{align*}
\E[S_{T_2} \mid \mathcal{F}_{T_1}] &= S_{T_1} \cdot 1 = S_{T_1}.
\end{align*}
Therefore, the expected future price, conditional on all information up to that point, equals the current price, proving that $\{S_0, S_{T_1}, S_{T_2}\}$ is a martingale with respect to $\mathbb{F}$.
\end{proof}
In the following, we will present two subcases of the additive mixture that are utilized in our numerical experiments: the NIG \citep{BarndorffNielsen1997} and the CGMY \citep{carr2002fine} mixture.
\subsection{The NIG mixture}
The NIG mixture uses the NIG distribution as building block. The first increment $X_{T_1}$ is an NIG random variable with parameters  $(\sigma_1,\kappa_1,\eta_1)$ and characteristic function $\Psi_1(u):=\Psi(u;\sigma_1,\kappa_1,\eta_1,T_1)$ where

\[
\Psi(u;\sigma,\kappa,\eta,t) = 
	\exp\left(\frac{t}{\kappa}\left(1-\sqrt{1+2\kappa\left(iu(1/2+\eta)\sigma^2+\frac{u^2\sigma^2}{2}\right)}\right)-iu\mu t\right)\;\;.
\]
The quantity  $\sigma>0$ is linked to the level of volatility, $\kappa>0$ to the convexity of the smile, $\eta>0$ to the skew and $\mu := \frac{1-\sqrt{1+2\kappa\eta\sigma^2}}{\kappa}
$ is such that $\Psi(-i;\sigma,\kappa,\eta,t)=1$ to ensure martingality.  It is possible to consider also $\eta \leq 0$, but this is inconsistent with the negative equity skew. The second increment is built via a mixture of random variables with characteristic function $\Psi_\Delta^{(i)}(u)=\Psi(u;\sigma_2,\kappa_2,\eta_2^{(i)},\tau)$.
The VIX options and futures can be computed in closed form because in this framework \begin{equation}
\E\big[\Delta X^{(i)}\big] = \tau\,\bar e_i^{NIG}, \qquad
\bar e_i^{NIG} :=  -\left( \left(\frac{1}{2}+\eta_2^{(i)}\right)\sigma_2^2 +  \frac{1-\sqrt{1+2\kappa_2\eta_2^{(i)}\sigma_2^2}}{\kappa_2} \right),
\qquad \tau = T_2-T_1 .
\label{eq:ebar1}
\end{equation}
\subsection{The CGMY mixture}
The CGMY mixture uses CGMY distributions as building block. CGMY allows for 4 parameters, but we consider just three for consistency with the NIG case.

The first increment $X_{T_1}$ is a CGMY random variable with parameters  $(\sigma_1,\kappa_1,\eta_1)$ and characteristic function $\Psi_1(u):=\Psi(u;\sigma_1,\kappa_1,\eta_1,T_1)$ where,
$$\Psi(u; \sigma, \kappa, \eta,t) = \exp\left( t \left[ 1 - \left( 1 + \sigma^2 \left( i u \left( \frac{1}{2} + \eta \right) + \frac{u^2}{2} \right) \right)^\kappa + i u \left( (1 + \eta \sigma^2)^\kappa - 1 \right) \right] \right)\;\;.$$
 Also in this case, $\sigma>0$ is linked to the level of volatility,  $\eta>0$ to the skew and $\mu = 1 - (1 + \eta\sigma^2)^\kappa$.
The parameter $\kappa > 0$ is related to the intensity of small jumps (it regulates finite and infinite variation), and is a different way to control the convexity of the smile with respect to the NIG approach.

Also in this case, the VIX options and futures can be computed  in closed form because
\begin{equation}
\E\big[\Delta X^{(i)}\big] = \tau\,\bar e_i^{CGMY}, \qquad
\bar e_i^{CGMY} := \big(1+\eta_2^{(i)}\sigma_2^2\big)^{\kappa_2}-1 - \kappa_2\sigma_2^2\big(\tfrac12+\eta_2^{(i)}\big),
\qquad \tau = T_2-T_1 .
\label{eq:ebar2}
\end{equation}

\section{The calibration problem}
\label{sec:problem}
In this section, we define the joint calibration problem for SPX and VIX options in terms of dataset and objective function, and we present the considered optimization algorithms, discussing their convergence. 
\subsection{Problem setup and calibration objectives}
\label{sec:setup}

 We present calibration results on 28~May~2026 (the last Thursday of the month). Data are obtained from LSEG (close-of-day quotes).  We also consider an additional week of data from 10 to 17 July 2026 to test the robustness of the results. Options are filtered by excluding penny options and options with too-wide bid--ask as described in \citet{azzone2021synthetic}.  We also exclude strikes with deltas outside the range $[0.1,0.9]$ to focus on more liquid options. We target the joint calibration of  two SPX
maturities and one VIX maturity.
Table~\ref{tab:data} summarizes the three slices on the day of interest:
SPX $T_1$ (18~Jun~2026, $T_1=0.06$, $287$ options, forward $F_1=7531.89$),
SPX $T_2$ (17~Jul~2026, $T_2=0.14$, $440$ options, $F_2=7551.40$),
and VIX (17~Jun~2026, $T_{\vix}=0.05$, $26$ options,  $F_{\vix}^{\mathrm{mkt}}=18.61$). 
Although a one-day misalignment exists in reality, for simplicity we assume that the VIX derivative expiration coincides with the first SPX maturity, setting $T_{\vix} = T_1$ and that the VIX at maturity $T_1$ is computed with options with maturity $T_2$. We recover  SPX and VIX futures 
following the approach described in \citet{azzone2021synthetic}. We utilize the same methodology also to obtain the market implicit discount factors $B_0$.  Forwards and discount factors are recovered from put--call parity by regression, ensuring that discounts and futures are perfectly synchronized to option prices. %

\begin{table}[!htbp]
  \centering\small
  \caption{The three calibration slices (LSEG close-of-day quotes, 28~May~2026).}
  \label{tab:data}
  \begin{tabular}{lccccc}
    \toprule
    Slice & Expiry & $T$ & \#options & $B_0$ & $F$ \\
    \midrule
    SPX $T_1$ & 18~Jun~2026 & 0.06 & 287 & 99.72\% & 7531.89 \\
    SPX $T_2$ & 17~Jul~2026 & 0.14 & 440 & 99.41\% & 7551.40 \\
    VIX       & 17~Jun~2026 & 0.05 &  26 & 99.77\% &   18.61 \\
    \bottomrule
  \end{tabular}
\end{table}

 All models are scored by the same three objectives, considered
separately for the multi-objective solvers and aggregated with weights $c=(c_1,c_2,c_3)$ for
single-objective calibration.  For options, we calibrate only on the mid price of out-of-the-money (OTM) instruments, while for VIX futures we consider the mid price. The three objectives are   the SPX implied-volatility fit for the two maturities, the VIX option fit, and the VIX-future error:
\begin{align}
f_1 &:= \sqrt{ \frac{1}{N_{\mathrm{SPX}}} \sum_{j \in \{1, 2\}} \sum_{i=1}^{N_{T_j}} \left( \frac{\hat{O}_{\mathrm{SPX}}(K_{j,i}, T_j) - O_{\mathrm{SPX}}(K_{j,i}, T_j)}{\mathcal{V}_{\mathrm{SPX}}(K_{j,i}, T_j)} \right)^2 }, \label{eq:RMSE_SPX} \\[1.5ex]
f_2 &:= \sqrt{ \frac{1}{N_{\mathrm{VIX}}} \sum_{i=1}^{N_{T_1}} \left( \frac{\hat{O}_{\mathrm{VIX}}(K_i, T_1) - O_{\mathrm{VIX}}(K_i, T_1)}{\mathcal{V}_{\mathrm{VIX}}(K_i, T_1)} \right)^2 }, \\[1.5ex]
f_3 &:= \big|\,\hat{F}_{\mathrm{VIX}}(T_1) - F_{\mathrm{VIX}}^{\mathrm{mkt}}(T_1)\,\big|. \label{eq:RMSE_FUTURES}
\end{align}
Here, $O(K, T)$ and $\hat{O}(K, T)$ denote the market and model prices for OTM options on the SPX (across maturities $T_1$ and $T_2$) and the VIX (for maturity $T_1$), which are weighted by the inverse of their respective Black--Scholes Vega $\mathcal{V}(K, T)$ to approximate the implied volatility error, while $F_{\mathrm{VIX}}^{\mathrm{mkt}}(T_1)$ and $\hat{F}_{\mathrm{VIX}}(T_1)$ represent the market price of the VIX future and its corresponding model-implied expected value at maturity $T_1$, with $N_{\mathrm{SPX}}$ and $N_{\mathrm{VIX}}$ indicating the total number of options in each calibration set. Moreover, the 
scalar score used to rank a single point is
\begin{equation}
p = c_1 f_1 + c_2 f_2 + c_3 f_3 .
\label{eq:p}
\end{equation}
This weighted  formulation that includes SPX smile, VIX smile and VIX future combined in a single
objective is consistent with the calibration set-up of \citet{abi2025joint,Grzelak2026}. In the implementation, we consider $c_1=1,$ $c_2=0.1$ and $c_3=0.5$ as in \citet{abi2025joint}. We tried different weights, but we obtained, on average, slightly worse results for all considered models.
Therefore, we directly use these weights when calibrating with a single-objective optimizer. Since a multi-objective optimizer yields a Pareto front across the three objectives, we apply the weights to identify its \emph{knee}: the point on the front that minimizes \eqref{eq:p}. This allows us to compare the single-objective optimum and the multi-objective knee using a single common metric.

\subsection{Optimization algorithms}
\label{sec:algos}

We compare six optimizers spanning single- and multi-objective, as well as gradient-based and gradient-free families. Specifically, the two single-objective solvers developed operate in two phases. First, a global exploration phase using differential evolution \citep[DE;][]{storn1997differential} locates the optimal region without requiring gradient information or an initial guess. Next, a local refinement phase converges to the optimum. For this second phase, we evaluate two variants: a Nelder--Mead (NM) simplex applied to the scalar weighted cost \eqref{eq:p}, and a least-squares (LS) strategy using a trust-region reflective Levenberg--Marquardt scheme \citep{Marquardt1963,Branch1999} applied to the residual vector constructed from \eqref{eq:RMSE_SPX}--\eqref{eq:p} with a numerical Jacobian. Operating directly on the residual vector rather than its scalar norm allows the method to build a Gauss--Newton model of the objective, making it computationally cheaper than the simplex method in this setting.

Next, within the family of multi-objective, gradient-free solvers, we introduce MOPSO and MOEA/D. MOPSO \citep{Coello2004} is a particle swarm optimization method that employs an external nondominated archive as well as crowding-distance selection. It explores from a diverse initial population and yields a broad Pareto front. To meet the assumptions of the convergence result in Appendix~\ref{appendix_A}, we add a full-box mutation: at each generation, each particle is redrawn uniformly in the parameter box with probability $p_m=0.02$ (its velocity is reset to zero), so that the search distribution has a density bounded below on the whole feasible set. In contrast, MOEA/D \citep{Zhang2007} decomposes the multi-objective problem into scalar subproblems along a set of weight vectors and solves them cooperatively. Each subproblem is optimized by drawing information solely from its neighborhood in the weight space via Tchebycheff scalarization \citep{Steuer1986}.
Their hyperparameters, including population and archive sizes, the number of generations, inertia, and decomposition weights, are tuned via Bayesian optimization using Optuna \citep{Akiba2019} to maximize the hypervolume of the resulting Pareto front. 

Furthermore, within the class of multi-objective gradient-based methods, we present LibMOON \citep{LibMOON2024}. LibMOON solves the multi-objective problem via gradient descent. For each preference vector $\Lambda$ lying on the objective simplex, it minimizes the scalarized cost $\sum_i \Lambda_i c_i f_i$. Gradients are computed using finite differences, with decision variables normalized to $[0,1]$ and an Armijo line search \citep{armijo1966minimization} to guarantee monotonic descent. Each preference vector yields a single point on the Pareto front. Because it relies on numerical differentiation, LibMOON requires deterministic and reasonably smooth objectives, and since it is a gradient descent method, we select 32 preference vectors on the objective simplex as starting points.

In summary, DE, MOPSO and MOEA/D perform global (random) exploration and need
no starting point, whereas the two local refiners, NM and LS, and LibMOON converge only from a point already close to the optimum.

Finally, we utilize a hybrid variant of MOPSO, in which the knee point of the Pareto front serves as the initial state for a local least-squares refinement. We call this variant MOPSO+LS.

We also point out that the additive mixture framework allows for a significant simplification of the calibration process. By construction, the parameters $a$ of the first increment $X_{T_1}$ exclusively govern the characteristic function $\Psi_1(u; a)$, which only affects the prices of SPX options at the first maturity $T_1$ via the Lewis formula \eqref{eq:lewis}. Importantly, these parameters have no impact on the VIX derivatives \eqref{eq:vixmix}, which depend solely on the expected future increments $\mathbb{E}[\Delta X^{(i)}]$ and the mixing weights $w_i$. 

Consequently, we can decouple the problem by adopting a two-step sequential calibration. In the first step, we determine the parameters of $X_{T_1}$ using a standard single-objective optimizer to minimize the pricing error on the $T_1$-SPX options. Once these parameters are fixed, we proceed to calibrate the parameters of the second increments $a^{(i)}$ and the mixture weights $w_i$. Because these remaining parameters simultaneously affect the SPX options at $T_2$ (through the product characteristic function \eqref{eq:opt3}) and the VIX options and futures at $T_1$ \eqref{eq:vixmix}, we apply the multi-objective optimizer or the weighted single-objective approach exclusively during this second step. This decoupling  reduces the dimensionality of the parameter space and improves the overall efficiency of the algorithm.  For additional details on the multi-objective solvers and the hybrid optimization schemes, we refer the reader to Appendix~\ref{appendix_B}.

A comprehensive discussion on the convergence of DE, NM, and LS strategies is available in \cite{kochenderfer2019algorithms}. In particular, given a sufficiently large computational budget, DE theoretically converges to the global optimum, whereas NM and LS (which are generally faster) can get stuck in a local optimum. These algorithms are standard in calibration problems and have been tested extensively. For multi-objective optimization, the literature is still growing, and applications to option pricing are scarce. In the next proposition, we prove the asymptotic convergence of the MOPSO for the joint calibration problem.

\begin{proposition}
    A MOPSO algorithm that satisfies Assumptions~\ref{hyp2}, \ref{hyp3} and~\ref{hyp4} in Appendix~\ref{appendix_A} applied to the three objectives in \eqref{eq:RMSE_SPX}--\eqref{eq:RMSE_FUTURES} converges to the true Pareto front for the Heston, Bates, quintic and additive mixture models.
\end{proposition}
  \begin{proof}
    We use Theorem \ref{th:MopsoConvergenceWeak} in Appendix~\ref{appendix_A}. The theorem guarantees the convergence of the MOPSO if Assumptions \ref{hyp1}--\ref{hyp4} in Appendix~\ref{appendix_A} are satisfied. By hypothesis, the MOPSO algorithm satisfies Assumptions \ref{hyp2}, \ref{hyp3}, and \ref{hyp4}. Therefore, it remains to verify that Assumption \ref{hyp1} holds for our specific calibration problem. 
    
    Assumption \ref{hyp1} requires the vector objective function $F(\Theta) = (f_1(\Theta), f_2(\Theta), f_3(\Theta))$ to be continuous on the compact decision domain $S$, where $\Theta \in S$ represents the parameter vector of the model. 
    
    Let us analyze the three objectives defined in \eqref{eq:RMSE_SPX}--\eqref{eq:RMSE_FUTURES}. The market quantities $O_{\mathrm{SPX}}$, $O_{\mathrm{VIX}}$, $F_{\mathrm{VIX}}^{\mathrm{mkt}}$, and the Black--Scholes Vegas $\mathcal{V}_{\mathrm{SPX}}$, $\mathcal{V}_{\mathrm{VIX}}$ are observed data and act as strictly positive constants with respect to the optimization variables $\Theta$. 
    
    Consequently, the objective functions $f_1, f_2$, and $f_3$ are continuous with respect to $\Theta$ if and only if the theoretical model prices $\hat{O}_{\mathrm{SPX}}(\Theta)$, $\hat{O}_{\mathrm{VIX}}(\Theta)$, and $\hat{F}_{\mathrm{VIX}}(\Theta)$ are continuous with respect to the parameters $\Theta$. 

We verify this for the  considered models.
In the context of the Bates model and its Heston subcase (where $\lambda = 0$), the characteristic function \eqref{eq:char_bates} is a composition of elementary continuous functions. Because the Fourier integrand decays exponentially and is bounded, the Lebesgue dominated convergence theorem (DCT) allows us to pass the limit through the integral, ensuring that the SPX option price $\hat{O}_{\mathrm{SPX}}(\Theta)$ obtained via Fourier inversion is continuous with respect to the parameter vector $\Theta$.

For VIX derivatives, the squared VIX \eqref{eq:Vix_formula_vol} relies on coefficients $a$ and $b$ that are explicitly continuous in $\Theta$. Furthermore, the parameters $c, u, v$, and $q$ defining the exact transition density \eqref{eq:pdf_bates_vol} are continuous transformations of the underlying model parameters. Since the modified Bessel function $I_q(\cdot)$ is continuous, the transition density $p(V_{T_1} | V_t)$ is continuous in $\Theta$. Applying the DCT to the numerical quadrature over this density guarantees that the expected values $\hat{O}_{\mathrm{VIX}}(\Theta)$ and $\hat{F}_{\mathrm{VIX}}(\Theta)$ are continuous.

Regarding the quintic OU model, VIX theoretical prices are evaluated through direct integration against a standard Gaussian density \eqref{eq:quinti_VIX_price}. The squared VIX is a polynomial $h(Y_{T_1})$ \eqref{eq:quintic_vix_formula} whose coefficients $\beta_i$ \eqref{eq:quintic_beta} and standard deviation $\sigma_{Y_{T_1}}$ are continuous in the model parameters. Consequently, the integrand in \eqref{eq:quinti_VIX_price} is continuous, and the DCT again ensures continuous VIX options and futures prices.

Conversely, pricing SPX options requires a Euler Monte Carlo scheme for the spot dynamics. Evaluating the expectation with different random sequences at each iteration introduces stochastic noise, effectively rendering the objective function discontinuous and violating Assumption \ref{hyp1}. To restore continuity, we freeze the random seed. By fixing the generated increments, the discretized Euler scheme maps the parameters $\Theta$ to the terminal log-price through a finite sequence of continuous algebraic operations. Since the vanilla option payoff is continuous, the sample average over the fixed paths makes $\hat{O}_{\mathrm{SPX}}(\Theta)$ a continuous function of $\Theta$.

Finally, we verify that Assumption \ref{hyp1} holds for the additive mixture framework, specifically for the NIG and CGMY subcases. 

For the SPX options, the theoretical price $\hat{O}_{\mathrm{SPX}}(\Theta)$ is computed via the Lewis formula \eqref{eq:lewis}. The explicit characteristic functions $\Psi(u)$ for both the NIG and CGMY distributions are analytic and strictly continuous with respect to their parameters. Because the Fourier integrand decays sufficiently fast, the DCT ensures that the resulting option price is  continuous in $\Theta$.

For the VIX derivatives, the additive framework provides a tractable analytical form. As shown in \eqref{eq:vixmix}, the prices $\hat{O}_{\mathrm{VIX}}(\Theta)$ and $\hat{F}_{\mathrm{VIX}}(\Theta)$ are simply exact finite convex combinations of the payoffs evaluated at $\theta_i$. The values $\theta_i$ depend on the expected increments $\mathbb{E}[\Delta X^{(i)}]$, which are given by closed-form algebraic expressions (see \eqref{eq:ebar1} and \eqref{eq:ebar2} for NIG and CGMY) that are continuous in the respective parameters. 

Consequently, Assumption \ref{hyp1} is satisfied and guarantees the theoretical convergence of the MOPSO algorithm for all these models.
\end{proof}

\section{Results}
\label{sec:results}
In this section, we report the calibration results for the considered models and algorithms. We discuss in detail calibration results on 28~May~2026 and report robustness results, in particular for the additive mixture, from 10 to 17~July~2026.
\subsection{Calibration results}
\label{sec:benchmarks}

We calibrate the Heston \citep{Heston1993}, Bates \citep{Bates1996} and quintic
OU \citep{AbiJaber2023} models and the additive NIG and CGMY mixtures.
For both additive mixtures we report the specification that randomizes the skew parameter,
with $N=5$ components $\eta_2^{(i)}$, $i=1,\dots,5$. Section~\ref{sec:mixture_calib} shows
that this choice is the most effective among the variants we tested and that it remains
stable across calibration dates. The models differ substantially in size. In particular, Heston has five
parameters ($v,\kappa_V,\bar V,\theta,\rho$), Bates eight (adding $\lambda,\mu_J,\sigma_J$),
the quintic OU nine ($\alpha_0,\alpha_1,\alpha_3,\alpha_5,\rho,H$ and the three parameters
$a,b,c$ of the forward variance curve $\xi_0(t)=a e^{-bt}+c(1-e^{-bt})$, with $\varepsilon=1/52$
fixed),
and each additive mixture fourteen: three for the first increment $(\sigma_1,\kappa_1,\eta_1)$
and eleven for the second ($\sigma_2$, $\kappa_2$, the five $\eta_2^{(i)}$ and four free
weights, the fifth being fixed by $\sum_i w_i=1$).

For each model we report the knee/optimum on the common metric $p$, the
three objectives, and the cost. We recall that the hyperparameters of the gradient-free solvers (MOPSO
population/generations, MOEA/D weights) are tuned beforehand for each model by Bayesian optimization (Optuna), maximizing hypervolume. The Bayesian optimization procedure is simplified for the quintic model due to the higher computational cost compared to the alternatives.

Table~\ref{tab:bench} reports the calibration results on 28~May~2026 for the Heston and Bates models for DE+NM, DE+LS, MOPSO and MOEA/D solvers, and results for all solvers (considering also the LibMOON and MOPSO+LS) for the best-performing models: the
quintic, the additive CGMY and NIG mixtures.

Heston and Bates cannot reproduce the VIX smile ($f_2\approx0.16$--$0.17$ regardless of the
optimizer). The jumps of Bates ($\lambda=0.031$) improve the SPX fit ($f_1=0.0033$ against
$0.0122$ for Heston), but they leave the VIX smile essentially flat. For this reason, we focus on
the quintic and the additive mixture models.

For all models, we report the common score $p$ of the single-objective solution or of the
multi-objective knee, the three objectives $f_1$, $f_2$ and $f_3$, and the computational time
in seconds. DE+NM, DE+LS and MOPSO+LS behave similarly in solution quality (the exception being MOPSO+LS on
the NIG mixture, $p=0.0074$) and, for the quintic and the additive mixtures, attain the best values
of $p$ and of the three individual objectives. The knees identified by MOPSO, MOEA/D and LibMOON are generally worse
in $p$, by a factor of up to about six. This is expected:
multi-objective algorithms spread their budget over the whole Pareto front and cannot compete
with a single-objective optimizer that minimizes the aggregated metric directly.

Computational cost varies substantially across methods. DE+NM is always slower than DE+LS,
by a factor between $1.3$ (Heston) and almost $7$ (NIG mixture). MOPSO is consistently faster
than DE+NM and, for the additive mixtures as well as for Heston and Bates, it is also faster than
DE+LS. LibMOON appears very efficient on the additive mixtures, but it is started from an already good optimum,
the DE+LS one, which accelerates its convergence considerably.

Table~\ref{tab:bench} also reports a plain LS run, i.e.\ the same trust-region least-squares
solver without the global DE stage, started from average parameter values within the
admissible ranges (each parameter at the midpoint of its bounds, and for the mixtures, equal
weights $w_i=1/N$). LS is by far the cheapest single-objective solver and, on this date,
it attains values of $p$ close to those of DE+LS. Being a purely local method, however, LS
can be less stable, as its outcome may depend on the chosen starting point, and the global DE
stage removes this dependence. For this reason, in the rest of the paper we focus on DE+LS.

In terms of calibration quality, the competitive models are the quintic and the additive
mixtures. Both additive mixtures attain the best overall score $p$, the NIG mixture being
the better of the two. They improve on the quintic by $25$--$50\%$ in $p$ and by about $60\%$ in
the VIX smile objective $f_2$. With DE+LS, which is consistently the best or near-best
solver, the mixtures calibrate faster than Heston and Bates and more than ten times faster than
the quintic. Across all solvers, their cost is between five and more than a hundred times
lower than that of the quintic.

\begin{figure}[!htbp]
  \centering
  \makebox[\textwidth][c]{\includegraphics[width=\figwide]{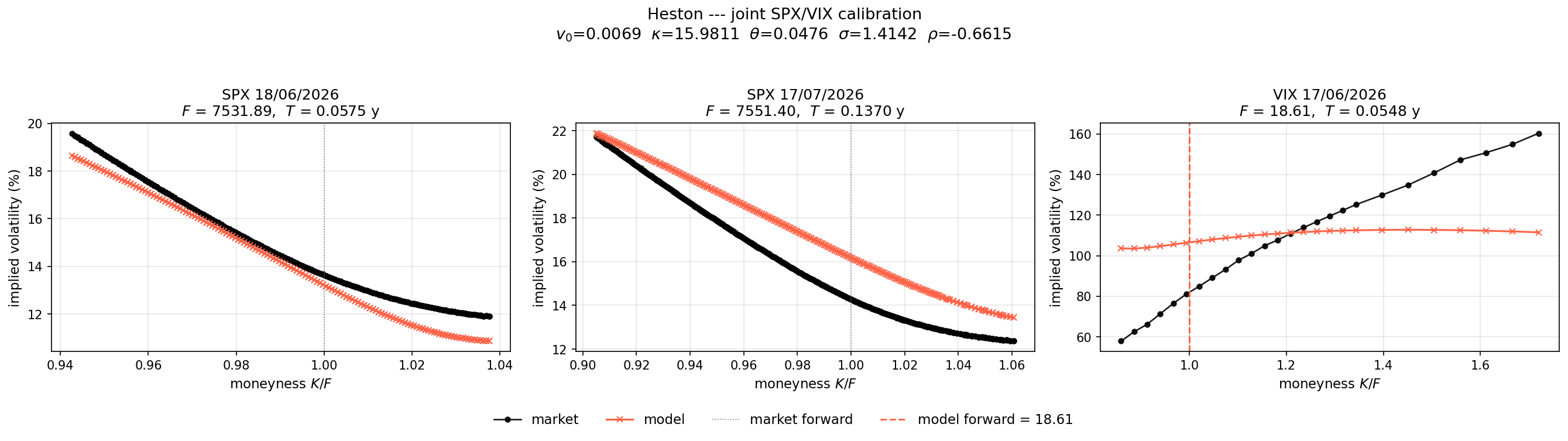}}\\[4pt]
  \makebox[\textwidth][c]{\includegraphics[width=\figwide]{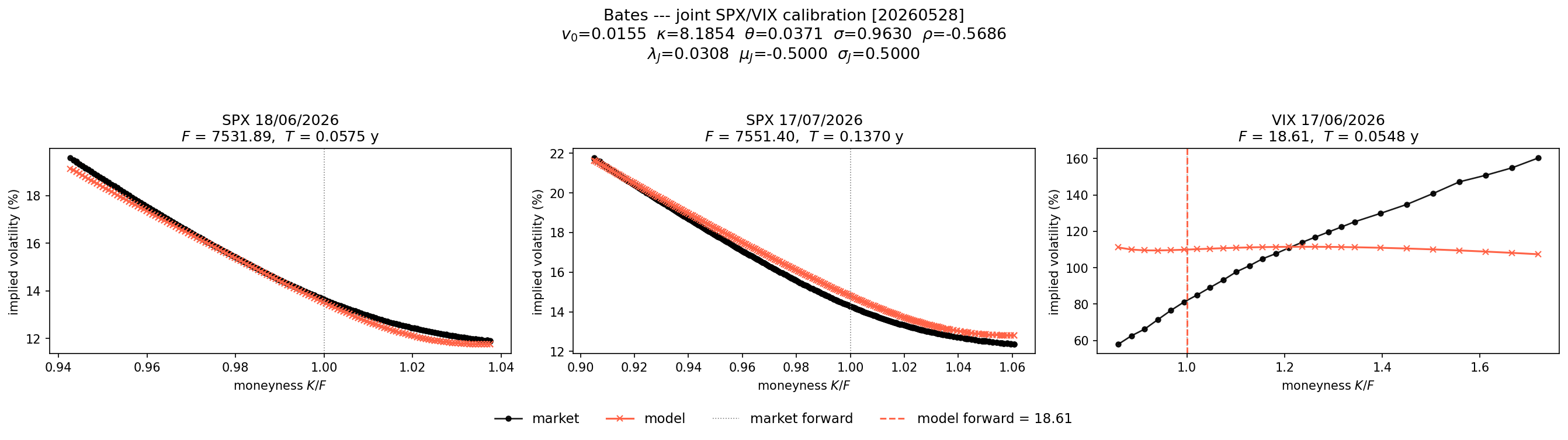}}\\[4pt]
  \makebox[\textwidth][c]{\includegraphics[width=\figwide]{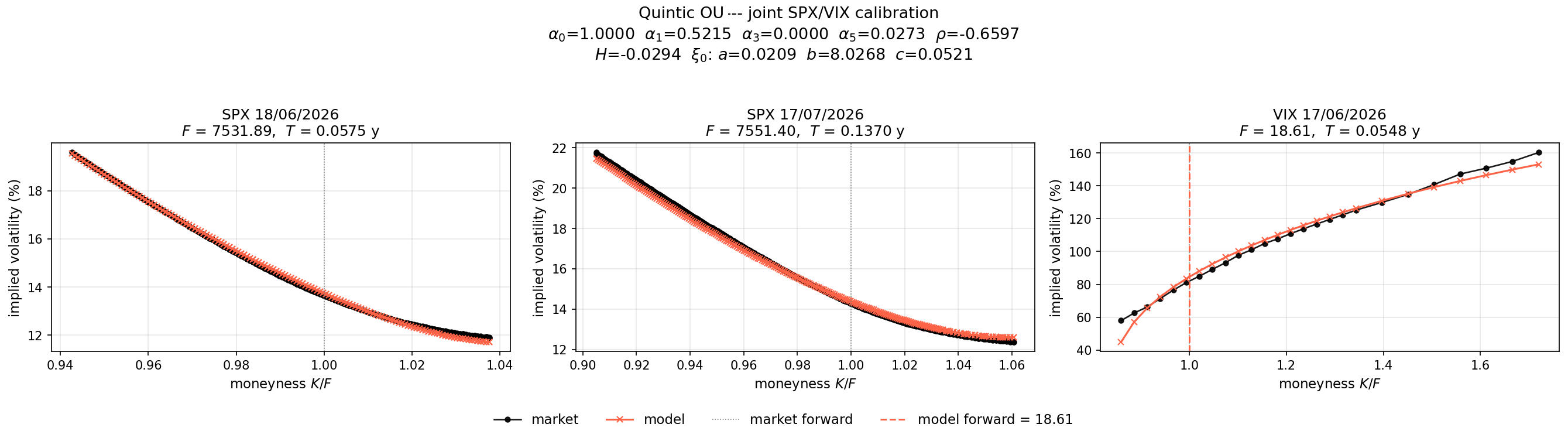}}
  \caption{Best fitted SPX/VIX smiles: Heston (top), Bates (middle), quintic OU
    (bottom). The affine models miss the VIX smile, the quintic
    tracks it.}
  \label{fig:bench_smiles}
\end{figure}

\begin{table}[!t]
  \centering\scriptsize
  \renewcommand{\arraystretch}{0.95}
  \setlength{\tabcolsep}{3pt}
  \caption{ Calibration results on 28~May~2026 for the Heston and Bates models for DE+NM, DE+LS, LS, MOPSO and MOEA/D methods, and results for all solvers (considering also the LibMOON and MOPSO+LS) for the best-performing models: the
quintic, the additive CGMY and NIG mixtures.
For all models, we report the common score $p$ either of the single-objective solver solution or of the multi-objective knee, the three objectives $f_1$, $f_2$ and $f_3$ and the computational time in seconds. }
\label{tab:bench}
\begin{tabular}{l l c c c c r}
    \toprule
    Model & Solver & $p$ & $f_1$ & $f_2$ & $f_3$ & $t$\,(s) \\
    \midrule
    \multirow{5}{*}{Heston}
     & DE\,$+$\,NM & 0.0283 & \textbf{0.0122} & 0.1587 & 0.0004 & 959 \\
     & DE\,$+$\,LS & 0.0283 & \textbf{0.0122} & 0.1587 & 0.0004 & 716 \\
     & LS & 0.0283 & \textbf{0.0122} & 0.1587 & 0.0004 & \textbf{9} \\
     & MOPSO  & 0.0340 & 0.0127 & 0.1949 & 0.0037 & 196 \\
     & MOEA/D & \textbf{0.0281} & 0.0123 & \textbf{0.1577} & \textbf{0.0000} & 208 \\
    \midrule
    \multirow{5}{*}{Bates}
     & DE\,$+$\,NM & \textbf{0.0205} & \textbf{0.0033} & 0.1709 & \textbf{0.0002} & 4303 \\
     & DE\,$+$\,LS & \textbf{0.0205} & \textbf{0.0033} & 0.1709 & \textbf{0.0002} & 1740 \\
     & LS & 0.0214 & 0.0040 & \textbf{0.1701} & 0.0007 & \textbf{37} \\
     & MOPSO  & 0.0322 & 0.0119 & 0.1751 & 0.0055 & 495 \\
     & MOEA/D & 0.0399 & 0.0181 & 0.2137 & 0.0008 & 488 \\
    \midrule
    \multirow{7}{*}{quintic OU}
     & DE\,$+$\,NM & 0.0130 & 0.0070 & 0.0557 & 0.0008 & 17\,502 \\
     & DE\,$+$\,LS & \textbf{0.0049} & 0.0011 & \textbf{0.0374} & \textbf{0.0001} & 6525 \\
     & LS & \textbf{0.0049} & \textbf{0.0010} & 0.0376 & \textbf{0.0001} & \textbf{2901} \\
     & MOPSO  & 0.0207 & 0.0055 & 0.0869 & 0.0131 & 11\,911 \\
     & MOEA/D & 0.0181 & 0.0124 & 0.0556 & 0.0002 & 11\,601 \\
     & LibMOON & 0.0058 & 0.0012 & 0.0400 & 0.0012 & 7271 \\
     & MOPSO\,$+$\,LS & \textbf{0.0049} & \textbf{0.0010} & 0.0377 & \textbf{0.0001} & 14\,543 \\
   \midrule
    \multirow{7}{*}{\shortstack[l]{Add.\ CGMY mixture}}
      & DE\,$+$\,NM & \textbf{0.0036} & 0.0021 & \textbf{0.0151} & \textbf{0.0000} & 3590 \\
      & DE\,$+$\,LS & 0.0037 & 0.0021 & 0.0165 & \textbf{0.0000} & 571 \\
      & LS & 0.0069 & \textbf{0.0008} & 0.0607 & \textbf{0.0000} & 75 \\
      & MOPSO  & 0.0157 & 0.0032 & 0.0911 & 0.0068 & 184 \\
      & MOEA/D & 0.0131 & 0.0057 & 0.0711 & 0.0006 & 207 \\
      & LibMOON & 0.0152 & 0.0026 & 0.1177 & 0.0016 & \textbf{59} \\
      & MOPSO\,$+$\,LS & 0.0037 & 0.0021 & 0.0165 & \textbf{0.0000} & 892 \\
    \midrule
    \multirow{7}{*}{\shortstack[l]{Add.\  NIG mixture}}
      & DE\,$+$\,NM & \textbf{0.0024} & 0.0010 & 0.0144 & \textbf{0.0000} & 3280 \\
      & DE\,$+$\,LS & \textbf{0.0024} & 0.0010 & \textbf{0.0142} & \textbf{0.0000} & 490 \\
      & LS & 0.0025 & \textbf{0.0009} & 0.0156 & \textbf{0.0000} & \textbf{43} \\
      & MOPSO  & 0.0142 & 0.0016 & 0.1148 & 0.0022 & 80 \\
      & MOEA/D & 0.0129 & 0.0044 & 0.0822 & 0.0006 & 196 \\
      & LibMOON & 0.0152 & 0.0025 & 0.1245 & 0.0004 & 59 \\
      & MOPSO\,$+$\,LS & 0.0074 & 0.0013 & 0.0605 & 0.0001 & 288 \\
    \bottomrule
\end{tabular}
\end{table}
\noindent
Figure~\ref{fig:bench_smiles} shows the corresponding fitted smiles for Heston, Bates and the
quintic: the two affine models track the SPX smiles and leave the VIX smile flat, Bates fitting
the second SPX maturity better thanks to its jumps, whereas the quintic follows the VIX smile
closely, with only slight deviations in the tails.

\begin{figure}[!htbp]
  \centering
  \makebox[\textwidth][c]{\includegraphics[width=\figwide]{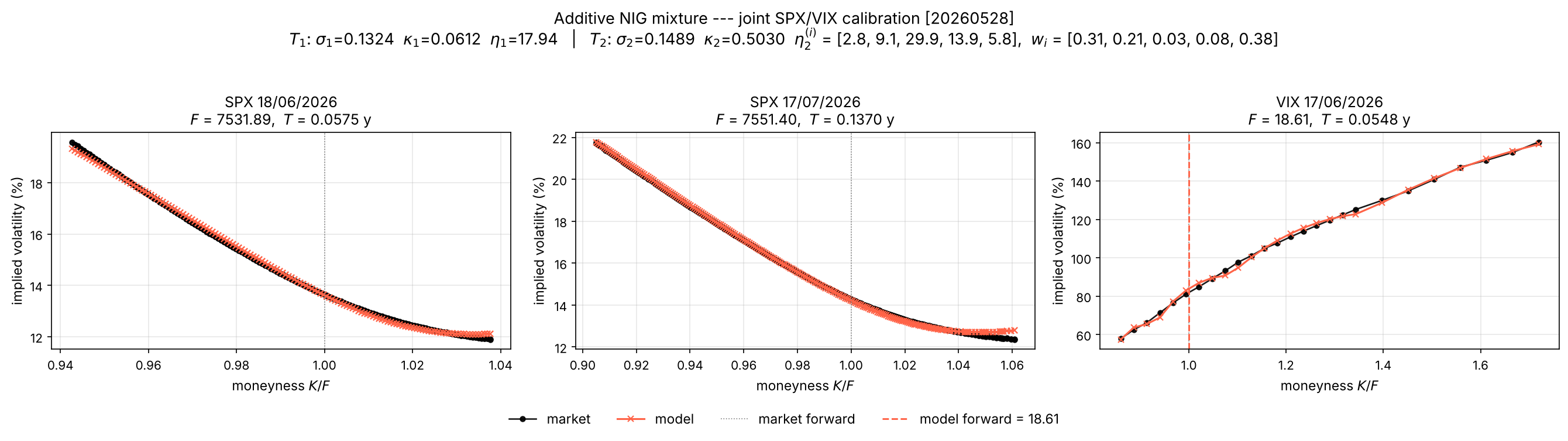}}\\[4pt]
  \makebox[\textwidth][c]{\includegraphics[width=\figwide]{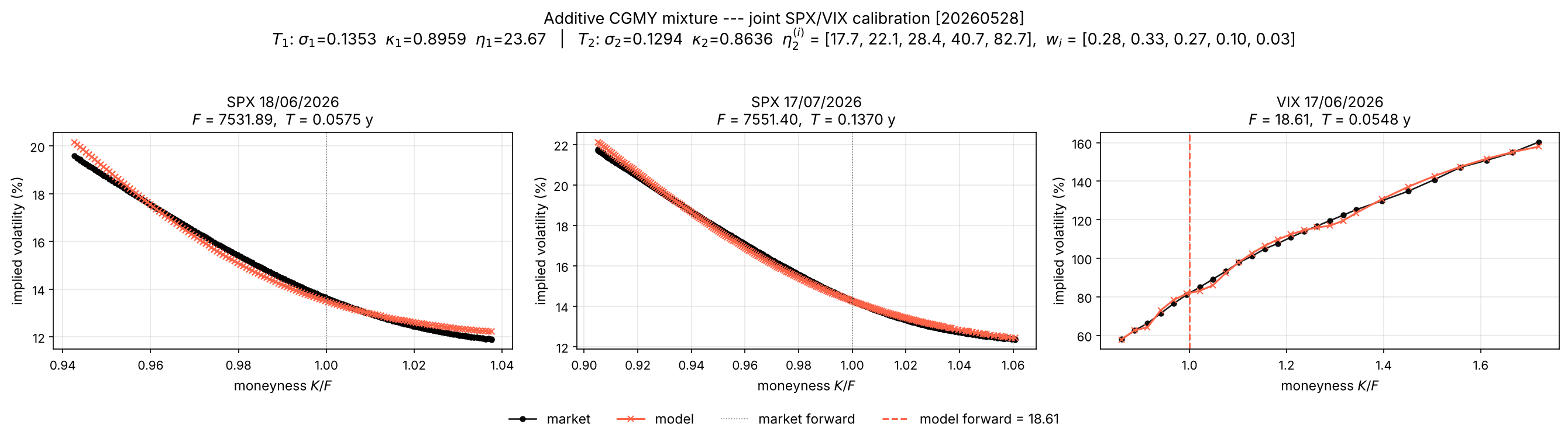}}
  \caption{Additive $\eta$-mixtures ($N=5$), fit on 28~May~2026: fitted SPX
    ($T_1,T_2$) and VIX smiles for the NIG mixture on the top and the CGMY mixture on the bottom
    (black: market; red: model).}
  \label{fig:mix_smile}
\end{figure}

Figure~\ref{fig:mix_smile} reports the same smiles for the additive NIG and CGMY mixtures.

To further analyze  the calibration performance, in
Table~\ref{tab:crossmodel}, we report the root-mean-square error (RMSE) for the two SPX smiles and the VIX smile for the best-performing calibration algorithm (in terms of $p$) of each model, and for every model this is DE+LS, whose $p$ coincides with the best value of Table~\ref{tab:bench} up to $2\cdot10^{-4}$. 
On the VIX smile the mixtures are clearly better: $1.65$ vol points for the CGMY mixture
and $1.42$ for the NIG mixture, against $4.06$ for the quintic, $25.8$ for Heston and $29.0$ for Bates, i.e.\ an improvement of
$2.5$ times (CGMY) and $2.9$ times (NIG) over the best benchmark and of $16$--$20$ times over
the affine ones. On the SPX smiles the improvement is
less pronounced: the NIG mixture is as accurate as the quintic ($0.10$/$0.10$ vol points
against $0.10$/$0.11$), while the CGMY mixture stays within a few tenths of a vol point ($0.25$/$0.16$).

\begin{table}[!htbp]
  \centering\small
  \caption{$\RMSEspx$, $\RMSEvix$, $p$ and computational cost for each model (DE+LS). RMSE in vol points. The quantity $|\Delta F_{\vix}|=|\E^{\Q}[\vix_{T_1}]-F_{\vix}|$ is the calibration error on the VIX future (in VIX points), $F_{\vix}$ being the futures price recovered from put--call parity, i.e.\ the objective $f_3$.}
  \label{tab:crossmodel}
  \begin{tabular}{lccccr}
    \toprule
    Model & $\RMSEspx$ ($T_1$/$T_2$) & $\RMSEvix$ & $p$ & $|\Delta F_{\vix}|$ & $t$\,(s) \\
    \midrule
    Heston            & 0.92 / 1.80 & 25.77 & 0.0283 & 0.0004 & 716 \\
    Bates             & 1.01 / 0.82 & 28.98 & 0.0205 & 0.0002 & 1740 \\
    quintic OU        & \textbf{0.10} / 0.11 & 4.06  & 0.0049 & 0.0001 & 6525 \\
    Add.\ CGMY mixture  & 0.25 / 0.16 & 1.65 & 0.0037 & \textbf{0.0000} & 571 \\
    Add.\  NIG mixture & \textbf{0.10 / 0.10} & \textbf{1.42} & \textbf{0.0024} & \textbf{0.0000} & \textbf{490} \\
    \bottomrule
  \end{tabular}
\end{table}

In summary, the affine benchmarks are fast but cannot reproduce the VIX smile, whatever the
solver, and the jumps of Bates improve the SPX fit but not the VIX. The quintic OU fits both
smiles with nine parameters, but its parsimony comes at a high computational cost, since every evaluation of the SPX smile requires a Monte Carlo simulation. The additive
mixtures use fourteen parameters, five more than the quintic, yet they give the best joint
fit at a fraction of its cost, for two reasons. First, every price is available in closed form
(Lewis formula for the SPX, finite weighted sums for the VIX), so an evaluation is cheap.
Second, the three parameters of $X_{T_1}$ are calibrated separately on the $T_1$-SPX smile
(Section~\ref{sec:algos}), so the joint search runs over eleven dimensions only, keeping the computational cost low. In the next section, we discuss the mixture calibration in  detail and elaborate on how separating the parameter search also improves parameter stability when recalibrating over consecutive dates.

\subsection{Calibrating the mixture}
\label{sec:mixture_calib}
In this section, we describe in detail the calibration procedure for the additive mixture. In particular, we focus on the CGMY mixture. The same analysis for the NIG case is reported in Appendix~\ref{appendix_NIG}.

The configuration reported in Table~\ref{tab:bench} was selected after testing different
randomized mixtures on $\sigma$, on $\kappa$, on $\eta$, and combinations and
 mixture components $N=1,\dots,6$. The selected model is the
$\eta$-mixture with $N=5$ components (one shared
$\sigma,\kappa$, five $\eta_i$ and weights). It attains a joint SPX/VIX fit with
$\RMSEspx\approx0.25/0.16$ ($T_1/T_2$) and $\RMSEvix\approx1.65$ vol
points and $F_{\vix}=18.61$, at a weighted cost $p\approx0.0037$ with DE+LS ($0.0036$ with DE+NM). In all considered cases, the calibration is very fast and can be computed in minutes.
In Table~\ref{tab:mix_variants}, we report the calibration performance of the different mixture models on the reference date. Among the additive variants, we consider mixing all parameters jointly, mixing $\eta$, mixing $\eta$ and $\kappa$ jointly, and mixing $\eta$ according to a parametric distribution, a log-normal plus a constant, following the approach of \citet{Grzelak2026}: $\eta_2^{(i)}=\eta_0+\exp\big(m+s\sqrt{2}\,x_i\big)$, where $x_i$ and the weights $w_i$ are the nodes and weights of a $9$-point Gauss--Hermite quadrature. We employ 5 mixture components for each non-parametric mixture, except for the case where all 3 parameters are mixed, where a reduced number is used to prevent the parameter count from becoming excessive. Mixing $\eta$ and $\kappa$ jointly attains a slightly lower $p$ than mixing $\eta$ alone ($0.0034$ against $0.0037$), but it requires four more parameters and about twice the calibration time. We therefore prefer the more parsimonious model that mixes solely $\eta$.

Note that at the first maturity, all alternatives exhibit identical errors because the mixture affects only the second maturity and the VIX. Interestingly, mixing all parameters fits the second maturity well but yields the worst VIX fit ($6.52$ vol points) and the highest $p$. This is likely because the parameter count becomes too high, causing the optimization solver to converge to a poor local minimum. Jointly mixing $\kappa$ and $\eta$ improves the second maturity and the VIX only marginally ($0.14$ against $0.16$ and $1.41$ against $1.65$ vol points). Furthermore, the parametric mixture, where in the second increment we calibrate only the constant $\eta_0$ and the parameters $m$ and $s$ of the log-normal distribution, together with the shared $\sigma_2$ and $\kappa_2$ (resulting in 8 parameters), also exhibits comparatively poor performance.

\begin{table}[!htbp]
  \centering\scriptsize
  \setlength{\tabcolsep}{4pt}
  \caption{Calibration performances of the different mixture models on the reference date. $|\Delta F_{\vix}|=|\E^{\Q}[\vix_{T_1}]-F_{\vix}|$ is the calibration error on the VIX future (in VIX points). RMSE in vol points.}
  \label{tab:mix_variants}
  \begin{tabular}{lcccccr}
    \toprule
    Variant & \#par & $\RMSEspx$ ($T_1$/$T_2$) & $\RMSEvix$ & $p$ &
    $|\Delta F_{\vix}|$ & $t$\,(s) \\
    \midrule
    Additive ($N=3$, all three parameters mixed)
      & 14 & \textbf{0.25} / \textbf{0.14} & 6.52 & 0.0085 & \textbf{0.0000} & 909 \\
    Additive ($N=5$, $\eta$)
      & 14 & \textbf{0.25} / 0.16 & 1.65 & 0.0037 & \textbf{0.0000} & 571 \\
    Additive ($N=5$, $\eta{+}\kappa$)
      & 18 & \textbf{0.25} / \textbf{0.14} & \textbf{1.41} & \textbf{0.0034} & \textbf{0.0000} & 1218 \\
    Additive ($N=9$, $\eta$, RAnD log-normal)
      & 8  & \textbf{0.25} / 0.16 & 5.04 & 0.0070 & \textbf{0.0000} & \textbf{537} \\
    \bottomrule
  \end{tabular}
\end{table}

\begin{figure}[!htbp]
  \centering
  \includegraphics[width=\textwidth]{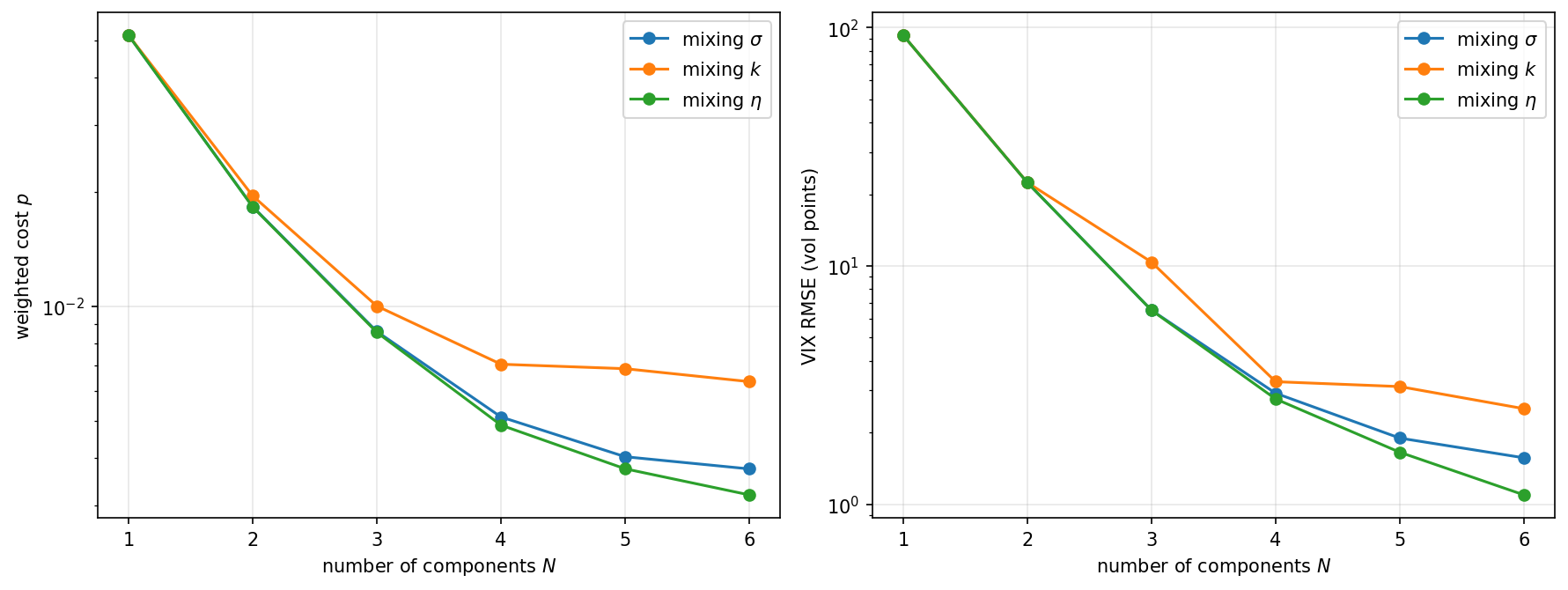}
  \caption{Calibration results over the number of mixture components $N$ for the three candidate mixed
    parameters.}
  \label{fig:sweep}
\end{figure}

Table~\ref{tab:sweep} and Figure~\ref{fig:sweep} show that the VIX fit improves monotonically with the number of mixture components,
from $92.9$ vol points at $N=1$ to $1.09$ at $N=6$.  Comparing the three candidates at $N=5$ (Figure~\ref{fig:sweep}), one has that mixing the volatility level $\sigma$ fits the VIX less well ($\RMSEvix=1.89$) and slightly worsens the SPX fit ($\RMSEspx=0.17$ at $T_2$), and mixing the index $\kappa$ degrades both fits ($\RMSEvix=3.12$, $\RMSEspx=0.48$). Finally, mixing the 
parameter  $\eta$ is best on {both} smiles ($\RMSEvix=1.65$, $\RMSEspx=0.16$). This is the main reason why we decided  to focus on the $\eta$ case.
Imposing a parametric law on $\eta$
(Gaussian, log-normal) is still dominated by the non-parametric mixture, quantifying the gain from
relaxing the parametric formalization.

\begin{table}[!htbp]
  \centering\small
  \caption{$\eta$-mixture calibration results over the number of components $N$. $N=1$ is the no-mixture, single-regime case. }
  \label{tab:sweep}
  \begin{tabular}{ccccccc}
    \toprule
    $N$ & \#par$_{T_2}$ & $p$ & $f_1$ & $f_2$ & $\RMSEspx^{T_2}$ & $\RMSEvix$ \\
    \midrule
    1 & 3  & 0.0517 & \textbf{0.00202} & 0.4967 & \textbf{0.138} & 92.91 \\
    2 & 5  & 0.0183 & 0.00207 & 0.1584 & 0.154 & 22.38 \\
    3 & 7  & 0.0085 & 0.00208 & 0.0641 & 0.156 &  6.52 \\
    4 & 9  & 0.0049 & 0.00208 & 0.0276 & 0.156 &  2.77 \\
    5 & 11 & 0.0037 & 0.00209 & 0.0165 & 0.157 &  1.65 \\
    6 & 13 & \textbf{0.0032} & 0.00209 & \textbf{0.0109} & 0.157 & \textbf{1.09} \\
    \bottomrule
  \end{tabular}
\end{table}

\begin{figure}[!htbp]
  \centering
  \includegraphics[width=\textwidth]{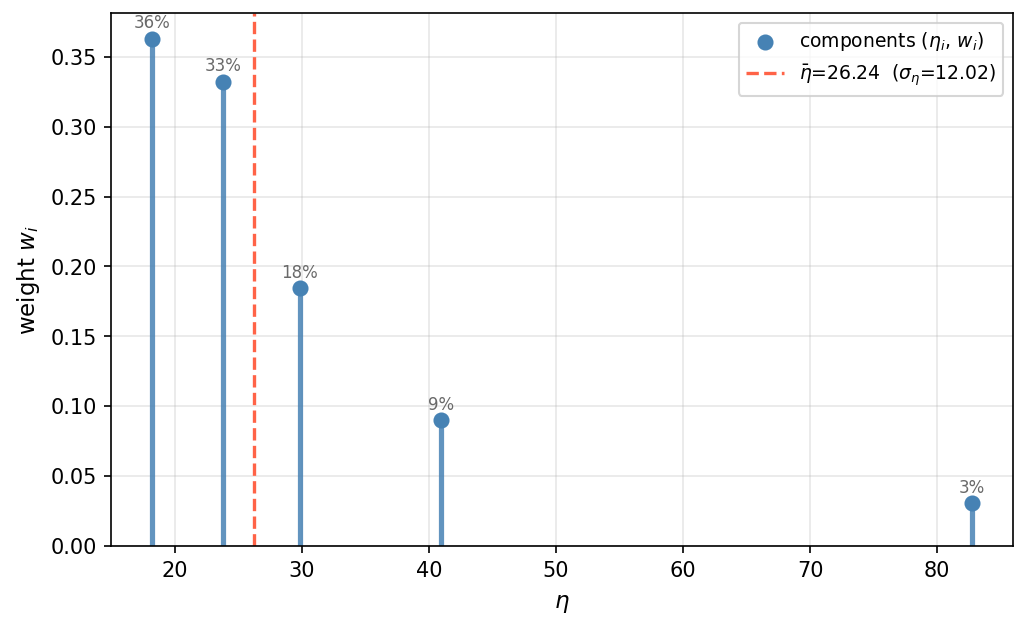}
  \caption{Empirical distribution of the calibrated $\eta$ on the reference date
    (28~May~2026). }
  \label{fig:eta_hist}
\end{figure}

In Figure~\ref{fig:eta_hist}, we plot the empirical distribution of the calibrated $\eta$ on the reference date
    (28~May~2026). We can observe a cluster of moderate $\eta$ values where most of the probability is concentrated and a tail value around $80$ with probability $0.03$. In the next section, we show how this distribution is preserved when recalibrating over consecutive dates.

In Appendix~\ref{appendix_parametric}, we discuss how this non-parametric distribution is consistent  with a parametric two-component log-normal. We find that this parametric law for $\eta_2$ with a large number of nodes attains a fit similar to
or better than the non-parametric mixture, with a smoother VIX smile. The calibrated law,
however, is the same as the non-parametric one for all practical purposes, while the computational cost grows with the number of nodes.

\subsection{Robustness across consecutive dates}
\label{sec:robustness}
\begin{figure}[!htbp]
  \centering
  \makebox[\textwidth][c]{\includegraphics[width=\figwide]{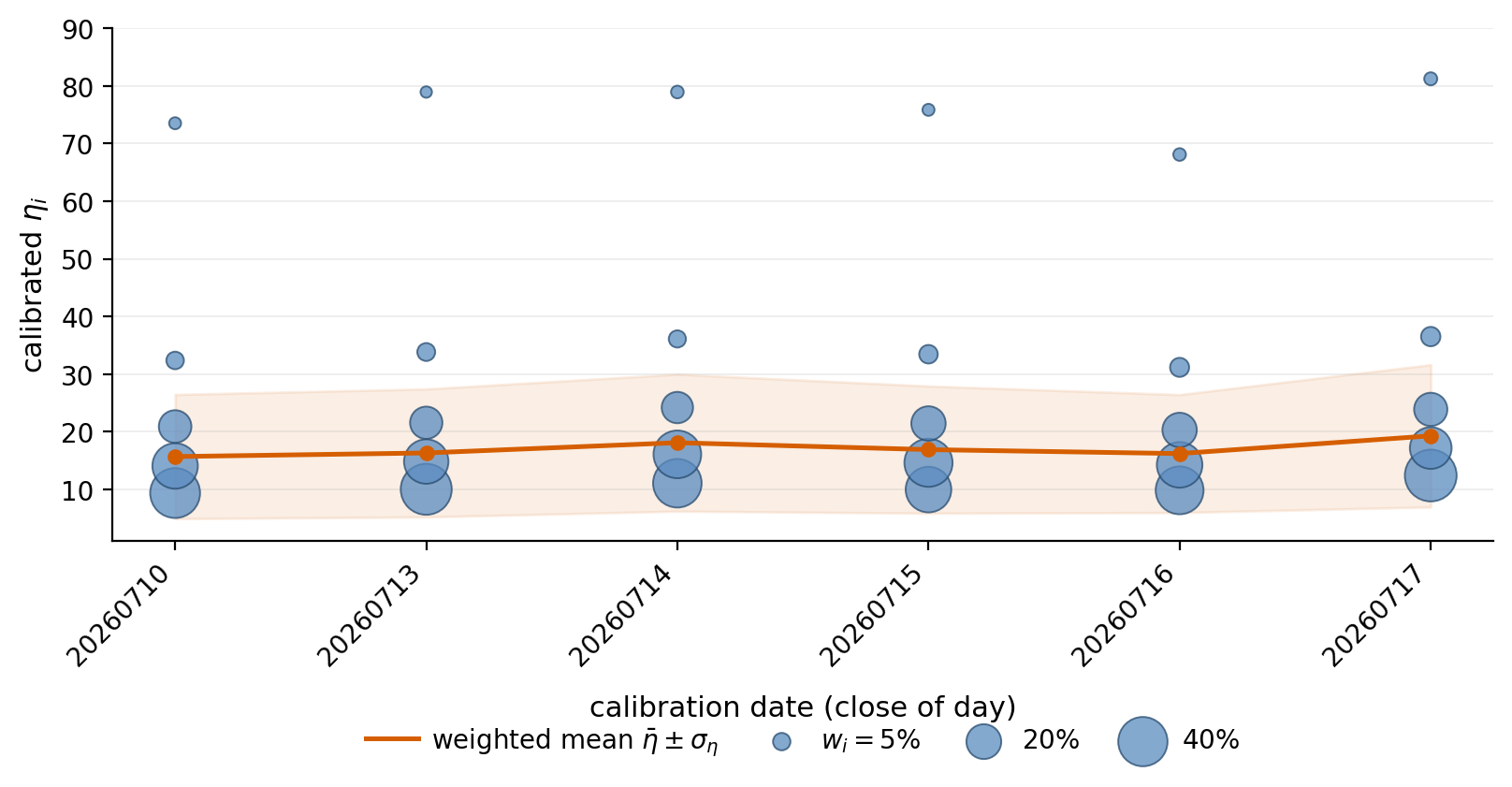}}
  \caption{Calibrated $\eta$-distributions per date (bubble size $\propto w_i$; red line:
    weighted mean $\bar\eta$). The mixture recovers essentially the same distribution on every
    date: a dominant moderate-$\eta$ cluster plus a small persistent far-right regime.}
  \label{fig:multidate_eta}
\end{figure}

To test whether the calibrated mixture is a
stable description of the market rather than a day-specific overfit, we recalibrate the
CGMY mixture ($\eta$-mixture, $N=5$) on six consecutive
days (10--17~July~2026) using DE+LS.
The results (Table~\ref{tab:multidate}) appear to be consistent over time. The joint fit is very good  on
every date ($\RMSEvix=1.42\pm0.08$ vol points, $\RMSEspx^{T_2}=0.21\pm0.03$,
weighted cost $p=0.0042\pm0.0006$), and  the calibrated
{distribution of} $\{\eta_i,w_i\}$, whose single-date form is shown
in Figure~\ref{fig:eta_hist}, remains essentially unchanged: its weighted mean is
$\bar\eta = 17.1 \pm 1.4$ (a standard deviation of around $8\%$) and its weighted dispersion
$\sigma_\eta = 11.2\pm0.8$ across the six days
(Figure~\ref{fig:multidate_eta}). The mixture thus recovers, day after day, essentially the
same two-scale structure: a dominant cluster of moderate $\eta$ ($\eta$ in the range $9$--$37$,
$\sim$$97\%$ of the weight) plus a small tail regime ($\eta$ in the range $68$--$81$,
$\approx2$--$3\%$ of the weight) that helps price the deep OTM VIX calls. This persistence indicates that the
mixture captures a structural feature of the joint surface rather than fitting noise.

\begin{table}[!htbp]
  \centering\small
  \caption{Mixture recalibrated on six consecutive dates (July 2026),
    $\eta$-mixture, $N=5$. RMSE in vol points;
    $\bar\eta,\sigma_\eta$ = weighted mean/dispersion of the calibrated $\eta$-distribution; CV is the coefficient of variation.}
  \label{tab:multidate}
  \begin{tabular}{lcccccr}
    \toprule
    Date & $\RMSEspx^{T_1}$ & $\RMSEspx^{T_2}$ & $\RMSEvix$ & $\bar\eta$ & $\sigma_\eta$ & $t$\,(s) \\
    \midrule
    10/07 & 0.24 & 0.16 & 1.35 & 15.7 & 10.8 & 1111 \\
    13/07 & 0.28 & 0.18 & 1.39 & 16.3 & 11.1 & 1094 \\
    14/07 & 0.36 & 0.22 & 1.56 & 18.1 & 11.9 & 1339 \\
    15/07 & 0.34 & 0.22 & 1.40 & 16.9 & 11.0 & 1376 \\
    16/07 & 0.33 & 0.23 & 1.34 & 16.2 & 10.2 & 1435 \\
    17/07 & 0.45 & 0.25 & 1.47 & 19.3 & 12.4 & 1357 \\
    \midrule
    mean & 0.33 & 0.21 & 1.42 & 17.1 & 11.2 & 1285 \\
    std  & 0.07 & 0.03 & 0.08 & 1.4 & 0.8 & 145 \\
    CV   & 22\% & 16\% & 6\% & 8\% & 7\% & 11\% \\
    \bottomrule
  \end{tabular}
\end{table}

For comparison, we run the same analysis on the
quintic model, the only benchmark that fits the VIX at all.\footnote{Each date is calibrated with DE+LS using $N=50{,}000$
Monte Carlo paths with a fixed seed.}
Table~\ref{tab:multidate_q} reports the outcome.
The quintic error is
$4.77\pm0.24$ vol points on the VIX against $1.42\pm0.08$ for the mixture, a factor $3.4$ that
is  steady on the entire set.
On the SPX smile the mixture is also ahead ($0.21\pm0.03$ against $0.33\pm0.04$ at $T_2$), which
is worth noting because on the single calibration date of Section~\ref{sec:mixture_calib} the ranking on that smile was reversed. On the aggregate score the mixture leads by a
factor $1.6$ ($0.0042\pm0.0006$ against $0.0069\pm0.0004$), and it does so at \SI{1285}{\second} per
date against \SI{18344}{\second}, a factor of $14$.

Moreover, the quintic coefficients scatter by $39$--$48\%$ of their own mean
($\alpha_0=0.18\pm0.07$, $\alpha_1=0.17\pm0.08$, $\alpha_5=0.031\pm0.013$) while the fit
they produce barely moves: $p$ varies by $6\%$ across the panel. Two parameters are less affected by this:
the spot--vol correlation $\rho=-0.781\pm0.038$ (coefficient of variation, CV, $5\%$) and $H=+0.080\pm0.013$ (CV $16\%$) are stable. 

Part of that scatter is linked to an overparametrization of the quintic rather than a numerical issue: since
$\sigma_t\propto p(Y_t)/\sqrt{\E[p(Y_t)^2]}$, multiplying every $\alpha_i$ by a common factor
leaves the dynamics unchanged, so $\alpha$ is identified only up to scale. But fixing this
does not remove the problem. The ratio $\alpha_1/\alpha_0$, which is scale-invariant, still
ranges from $0.52$ to $1.18$ over six consecutive trading days ($0.91\pm0.24$, CV $26\%$).

\begin{table}[!htbp]
  \centering\scriptsize
  \setlength{\tabcolsep}{4pt}
  \caption{The quintic OU model recalibrated on the same six July dates and contracts as the mixture
    panel of Table~\ref{tab:multidate}. RMSE in vol points, and $p=\sum_i c_i f_i$. Each day the starting point is  the previous day's
    optimum. CV is the
    coefficient of variation.}
  \label{tab:multidate_q}
 \begin{tabular}{lcccccccccr}
    \toprule
    Date & $\alpha_0$ & $\alpha_1$ & $\alpha_5$ & $\rho$ & $H$ &
    $\RMSEspx^{T_1}$ & $\RMSEspx^{T_2}$ & $\RMSEvix$ & $p$ & $t$\,(s) \\
    \midrule
    10/07 & 0.060 & 0.031 & 0.008 & $-0.848$ & $+0.068$ & 0.160 & 0.399 & 4.75 & 0.0074 & 30220 \\
    13/07 & 0.159 & 0.127 & 0.027 & $-0.756$ & $+0.081$ & 0.145 & 0.313 & 4.88 & 0.0068 & 14471 \\
    14/07 & 0.211 & 0.194 & 0.044 & $-0.784$ & $+0.097$ & 0.145 & 0.316 & 4.65 & 0.0066 & 15313 \\
    15/07 & 0.231 & 0.258 & 0.037 & $-0.749$ & $+0.072$ & 0.161 & 0.299 & 5.16 & 0.0072 & 15425 \\
    16/07 & 0.242 & 0.231 & 0.034 & $-0.754$ & $+0.070$ & 0.122 & 0.324 & 4.44 & 0.0064 & 16637 \\
    17/07 & 0.151 & 0.178 & 0.035 & $-0.798$ & $+0.094$ & 0.145 & 0.358 & 4.74 & 0.0070 & 17996 \\
    \midrule
    mean & 0.176 & 0.170 & 0.031 & $-0.781$ & $+0.080$ & 0.148 & 0.335 & 4.77 & 0.0069 & 18344 \\
    std  & 0.068 & 0.082 & 0.013 & 0.038 & 0.013 & 0.015 & 0.037 & 0.24 & 0.0004 & 5946 \\
    CV   & {39\%} & {48\%} & {41\%} & 5\% & 16\% & 10\% & 11\% & 5\% & 6\% & 32\% \\
    \bottomrule
  \end{tabular}
  \\[2pt]
  \end{table}
To test the stability of the calibration, we re-ran the calibration for 15~July~2026 starting from the same initial point used for 10~July~2026, rather than from the parameters calibrated on 14~July~2026. The recalibration yields essentially the same fit ($p = 0.0070$ and $\RMSEvix = 5.03$) but markedly different parameters: $\alpha_0=0.616$, $\alpha_1=0.564$, $\alpha_5=0.096$ and a decay of
  $\xi_0$ equal to $7.97$ instead of $0.82$.
\section{Conclusion}
\label{sec:conclusion}
We proposed a new approach to the joint calibration of SPX and VIX options based on
time-inhomogeneous mixtures of infinitely divisible increments.

First, we introduced a general framework: a discrete-time additive process in
which every increment is a convex combination of conditional infinitely divisible random
variables. We proved that the price process is a martingale under an explicit filtration
(Proposition~\ref{thm:mart}) and derived explicit pricing formulas for SPX options
\eqref{eq:lewis}, VIX futures and VIX options \eqref{eq:vixmix}. As two instances of the
framework, we considered the additive NIG and CGMY mixtures, in which the increments are
mixtures of NIG and CGMY random variables, respectively.

Second, we calibrated the proposed models on market data. On the reference date of 28~May~2026
both mixtures reproduce the two SPX smiles and the VIX smile simultaneously
(Figure~\ref{fig:mix_smile}), with the NIG mixture reaching $1.42$ vol points on the VIX and
$0.10$ vol points on both SPX maturities (Table~\ref{tab:crossmodel}). The model performs
well even when the mixture acts on a single parameter: randomizing only $\eta$
with $N=5$ components gives the best balance between accuracy and cost among the
variants we tested (Table~\ref{tab:mix_variants}), and the VIX fit improves monotonically with
the number of components (Table~\ref{tab:sweep} and Figure~\ref{fig:sweep}). Recalibrated on
six consecutive trading days in July~2026, on different contracts, the CGMY mixture keeps the same
accuracy ($\RMSEvix=1.42\pm0.08$ vol points), and the calibrated law
of the mixed parameter remains stable over time: its weighted mean moves within $\pm8\%$
($\bar\eta=17.1\pm1.4$) and its shape is recovered on every date
(Figures~\ref{fig:eta_hist} and~\ref{fig:multidate_eta}).

Third, we compared the mixtures with three benchmark models (Heston, Bates and the quintic
OU model) under single- and multi-objective optimizers (Table~\ref{tab:bench}).
Heston and Bates cannot reproduce the VIX smile (Figure~\ref{fig:bench_smiles}), so the
relevant benchmark is the quintic model. Against it, the additive mixtures are both more
accurate and faster: they improve the overall score  by $25$--$50\%$ and the VIX error by a
factor $2.5$--$2.9$ (Table~\ref{tab:crossmodel}), while calibrating more than ten times faster
($490$ and $571$ seconds against $6525$ seconds with DE+LS). Moreover, when recalibrating on consecutive days, the mixture parameters are more stable than those of the quintic model, which vary by up to $50\%$ from one day to the next (Table~\ref{tab:multidate_q}). On the optimizer
side, the single-objective DE+LS calibration is consistently the best or near-best solver to a
given accuracy, whereas the knees of the multi-objective fronts are generally dominated and
mainly provide information on the trade-off between the three objectives.

Overall, the additive mixtures of infinitely divisible increments offer an accurate, fast and stable joint
SPX/VIX calibration, which makes them a natural candidate for practical use, for instance in
the structuring and hedging of products that combine SPX and VIX options.

\section*{Acknowledgements}
G. Sbaiz acknowledges partial financial support from the Programma Operativo Complementare (POC) 2014--2020 of the Regione Autonoma Friuli-Venezia Giulia.
The authors are grateful to A. Calvia and  F. Russo for interesting comments on the topic. M. Azzone and G. Sbaiz are part of the INdAM Research group GNAMPA. M. Azzone is also grateful to R. Baviera and S. Pulido for interesting and insightful conversations on joint calibration with jump models.

\section*{Disclosure statement}
No potential conflict of interest was reported by the authors.

\section*{Data and code availability}
Option and futures quotes were obtained from LSEG and cannot be redistributed. The code
implementing all models, calibration procedures and experiments, together with instructions
to reproduce every table and figure, is available from the authors upon reasonable request.

\appendix

\section{Theoretical asymptotic convergence theorem for MOPSO}\label{appendix_A}
This appendix provides a proof of asymptotic convergence for the MOPSO solver under mild assumptions.

Let $S\subset\R^n$ be the decision domain, $F=(f_1,\dots,f_m)\colon S\to\R^m$
the objective to be minimized, and $\mu$ the Lebesgue measure. For
$a,b\in\R^m$, $a\prec b$ means $a_j\le b_j$ for all $j$ and $a\neq b$, while
$a<b$ means $a_j<b_j$ for all $j$. We say that $y$ dominates $x$ if $F(y)\prec F(x)$. $\Pset$ is the
set of nondominated points of $S$, $F(\Pset)$ represents the Pareto front, and
$\mathcal P_w=\{x\in S\mid\nexists\,y\in S:\ F(y)<F(x)\}$ is the weakly Pareto
optimal set. We introduce 
\[
\Delta(x)=\inf_{p\in F(\Pset)}\|F(x)-p\|_2,\qquad
S_\epsilon=\{x\in S\mid\Delta(x)<\epsilon\}.
\]
For a finite $X\subseteq S$, $\ND(X)$ is the set of its nondominated points.
$Q_t$ is the finite set of points evaluated at iteration $t$, and $H_t=Q_0\cup\dots\cup Q_t$.

We also recall that a set $U\subseteq S$ is relatively open if $U=S\cap O$
for some open $O\subseteq\R^n$.

\begin{assumption}\label{hyp1}
$S$ is compact with $S=\overline{\operatorname{int}S}$, and $F$ is continuous on $S$.
\end{assumption}

\begin{remark}
Under Assumption~\ref{hyp1}, $\Pset\neq\emptyset$ and $\Delta$ is continuous.
\end{remark}

\begin{assumption}\label{hyp2}
When the swarm update is applied to particle $i$,
\begin{align*}
v_i(t+1)&=w\,v_i(t)+c_1r_{1,i}(t)\odot(p_{best,i}(t)-x_i(t))
+c_2r_{2,i}(t)\odot(g_{best,i}(t)-x_i(t)),\\
x_i(t+1)&=x_i(t)+v_i(t+1),
\end{align*}
where the components of $r_{1,i}(t),r_{2,i}(t)$ are independent random
variables uniformly distributed on $[0,1]$, i.i.d.\ over $t$. Moreover $0\le w<1$,
$c_1,c_2>0$ and
\[
\rho(L)<1,\qquad
L=\begin{bmatrix}
1-2m_1+m_2 & 2w(1-m_1) & w^2\\
m_2-m_1 & w(1-2m_1) & w^2\\
m_2 & -2wm_1 & w^2
\end{bmatrix},
\quad m_1=\tfrac{c_1+c_2}{2},\ m_2=\tfrac{c_1^2+c_2^2}{3}+\tfrac{c_1c_2}{2}.
\]
For $c_1=c_2=c$, the condition $\rho(L)<1$ reads $c<12(1-w^2)/(7-5w)$
\citep{poli2009mean}.
\end{assumption}

\begin{assumption}\label{hyp3}
The archive is unbounded and elitist: $A_0=\ND(Q_0)$ and
$A_t=\ND(A_{t-1}\cup Q_t)$.
\end{assumption}

\begin{remark}
For implementation reasons, the archive of the proposed solver is bounded.
Theorems~\ref{th:MopsoConvergenceWeak} and~\ref{th:MopsoConvergence} refer
to its theoretical unbounded version.
\end{remark}

\begin{assumption}\label{hyp4}
At each iteration $t$, with probability $p_m\in(0,1]$ independent of the
past, a trial point $\tilde x_t\sim K_t(\Xi_t,\cdot)$ is generated and
evaluated. Here $\Xi_t$ is
the current state of the algorithm, and the Markov kernels $K_t$ satisfy
the condition \citep{hanne1999convergence}
\[
K_t(\xi,B)\ge\kappa\,\mu(B)\qquad\text{for some }\kappa>0,\text{ every state
}\xi\text{ and every Borel }B\subseteq S.
\]
\end{assumption}

\begin{theorem}\label{th:MopsoConvergenceWeak}
Under Assumptions~\ref{hyp1}, \ref{hyp3}, \ref{hyp4}, for every
$\epsilon>0$ there is an almost surely finite time $T_\epsilon$ such that
\begin{equation}\label{app_eq1weak}
A_t\cap S_\epsilon\neq\emptyset\qquad\text{for all } t\ge T_\epsilon .
\end{equation}
In particular $\lim_{t\to\infty}\Prob(A_t\cap S_\epsilon\neq\emptyset)=1$.
\end{theorem}

\begin{proof}
Fix $\epsilon>0$ and let $h=\sum_j f_j$. Since $F(y)\prec F(x)$ implies
$h(y)<h(x)$, a minimizer of $h$ over a set $X\subseteq S$ is nondominated in
$X$. In particular, the minimizers of $h$ over $S$ belong to $\Pset$.

By induction on $t$, $A_t=\ND(H_t)$. Indeed, if $A_{t-1}=\ND(H_{t-1})$, then, since $H_{t-1}$ is finite and $\prec$ is transitive, every point of $H_{t-1}\setminus
A_{t-1}$ is dominated by a point of $A_{t-1}$, so
$\ND(A_{t-1}\cup Q_t)=\ND(H_t)$. 

Now, let $\mu(B)>0$ and
$\beta=p_m\kappa\mu(B)$. By Assumption~\ref{hyp4}, for any realization of
iterations $1,\dots,t-1$, a point of $B$ is evaluated at iteration $t$ with
probability at least $p_m K_t(\Xi_t,B)\ge\beta$. Multiplying these probabilities, the probability that $B$ is missed during
iterations $1,\dots,T$ is at most $(1-\beta)^T\to0$, so $B$ is hit at an
almost surely finite time. Every nonempty relatively
open $U\subseteq S$ has $\mu(U)>0$, since it meets $\operatorname{int}S$
(Assumption~\ref{hyp1}).

At this point, let
$h^*=\min_S h$. There is $\eta>0$ with
$U_\eta=\{x\in S\mid h(x)<h^*+\eta\}\subseteq S_\epsilon$. Otherwise, there
are $x_k\in S$ with $h(x_k)\to h^*$ and $\Delta(x_k)\ge\epsilon$. A limit
point $\bar x$ minimizes $h$ over $S$, so $\bar x\in\Pset$ and
$\Delta(\bar x)=0$, while continuity gives $\Delta(\bar x)\ge\epsilon$.

$U_\eta$ is relatively open and nonempty, so it is hit at an almost surely finite time $T_\epsilon$. For
$t\ge T_\epsilon$, a minimizer $\hat x_t$ of $h$ over $H_t$ satisfies
$h(\hat x_t)<h^*+\eta$, hence $\hat x_t\in S_\epsilon$. Being a minimizer
of $h$ over $H_t$, $\hat x_t$ is nondominated in $H_t$, so
$\hat x_t\in\ND(H_t)=A_t$.
\end{proof}

Theorem~\ref{th:MopsoConvergenceWeak} does not give $A_t\subseteq S_\epsilon$.
This inclusion can fail when weakly Pareto optimal points lie away from the
front. The stronger result requires excluding this situation.

\begin{assumption}\label{hyp5}
Weakly Pareto optimal points lie on the closure of the front: $\Delta(x)=0$
for all $x\in\mathcal P_w$. Equivalently, every $x\in S$ with $\Delta(x)>0$
admits $y\in S$ with $F(y)<F(x)$. 
\end{assumption}

\begin{theorem}\label{th:MopsoConvergence}
Under Assumptions~\ref{hyp1}, \ref{hyp3}, \ref{hyp4}, \ref{hyp5}, for
every $\epsilon>0$ there is an almost surely finite time $T_\epsilon$ such
that
\begin{equation}\label{app_eq1}
\emptyset\neq A_t\subseteq S_\epsilon\qquad\text{for all } t\ge T_\epsilon .
\end{equation}
In particular $\lim_{t\to\infty}\Prob(A_t\subseteq S_\epsilon)=1$.
\end{theorem}

\begin{proof}
Fix $\epsilon>0$, and let $h$ be as in the proof of
Theorem~\ref{th:MopsoConvergenceWeak}. Recall from that proof that
$A_t=\ND(H_t)$ and that every nonempty relatively open subset of $S$ is hit
at an almost surely finite time.

Now, we consider the set
$K_\epsilon=\{x\in S\mid\Delta(x)\ge\epsilon\}$ which is compact, since $\Delta$ is
continuous. For $z\in K_\epsilon$, Assumption~\ref{hyp5} gives $y_z$ with
$F(y_z)<F(z)$. Let $\gamma_z=\min_j(f_j(z)-f_j(y_z))>0$ and define
\[
V_z=\{x\in S\mid F(x)>F(z)-\tfrac{\gamma_z}{2}\},\qquad
W_z=\{y\in S\mid F(y)<F(y_z)+\tfrac{\gamma_z}{2}\},
\]
with inequalities taken componentwise. Both sets are relatively open,
$z\in V_z$ and $y_z\in W_z$, and every point of $W_z$ dominates every point
of $V_z$. By compactness, $K_\epsilon\subseteq V_{z_1}\cup\dots\cup V_{z_K}$
for some $z_1,\dots,z_K$.

Each $W_{z_k}$ is relatively open and nonempty,
so all of them are hit by an almost surely finite time
$T_\epsilon$. For $t\ge T_\epsilon$, every $x\in H_t\cap K_\epsilon$ lies
in some $V_{z_k}$ and is dominated by an evaluated point of $W_{z_k}$, so
$x\notin\ND(H_t)=A_t$. Hence $A_t\subseteq S_\epsilon$. Finally,
$A_t\neq\emptyset$ because a minimizer of $h$ over the finite set $H_t$ is
nondominated in $H_t$, hence lies in $\ND(H_t)=A_t$.
\end{proof}

We now turn to the motion of a single particle. The next result shows that,
once its personal and global leaders coincide and stop changing, the particle
almost surely comes to rest at the common leader.

\begin{theorem}\label{th:MopsoKinematic}
Let Assumption~\ref{hyp2} hold and let $G_i$ be the event that there exist
$\tau\in\N$ and $q\in\R^n$ such that, for all $t\ge\tau$,
$p_{best,i}(t)=g_{best,i}(t)=q$ and particle $i$ evolves exactly by the
update of Assumption~\ref{hyp2}. Then, almost surely on $G_i$,
\begin{equation}\label{app_eq2}
\lim_{t\to\infty}\|v_i(t)\|_2=0\qquad\text{and}\qquad
\lim_{t\to\infty}x_i(t)=q .
\end{equation}
\end{theorem}

\begin{proof}
Fix a coordinate $k$ and let
$\varphi_t=c_1r_{1,i}^{(k)}(t)+c_2r_{2,i}^{(k)}(t)$, which are i.i.d.\ with
$\E[\varphi_t]=m_1$ and $\E[\varphi_t^2]=m_2$. Set
\[
M_t=\begin{bmatrix}1-\varphi_t & w\\ -\varphi_t & w\end{bmatrix},
\qquad \Phi(t,s)=M_{t-1}\cdots M_s .
\]

On $G_i$, for $t\ge\tau$, the quantities
$e(t)=x_i^{(k)}(t)-q^{(k)}$ and $u(t)=v_i^{(k)}(t)$ satisfy
$u(t+1)=w\,u(t)-\varphi_t e(t)$ and $e(t+1)=e(t)+u(t+1)$, i.e.\
$(e,u)^\top(t)=\Phi(t,\tau)\,(e,u)^\top(\tau)$. It therefore suffices to
show that, almost surely, $\Phi(t,s)\to0$ for every $s\in\N$.

Fix $s$ and $z\in\R^2$, and let
$Z(t)=\Phi(t,s)z$, so that $Z(t+1)=M_tZ(t)$, and
\[
\pi(t)=\bigl(\E[Z_1(t)^2],\ \E[Z_1(t)Z_2(t)],\ \E[Z_2(t)^2]\bigr)^\top .
\]
Since $\varphi_t$ depends only
on the coefficients drawn at iteration $t$, and $Z(t)$ only on
$\varphi_s,\dots,\varphi_{t-1}$, the two are independent and expectations of
their products factorize. For instance, $Z_2(t+1)=-\varphi_tZ_1(t)+w\,Z_2(t)$
gives
\[
\E[Z_2(t+1)^2]=m_2\,\E[Z_1(t)^2]-2wm_1\,\E[Z_1(t)Z_2(t)]+w^2\,\E[Z_2(t)^2],
\]
which is the third row of $L$. The other two rows follow in the same way
from $Z_1(t+1)^2$ and $Z_1(t+1)Z_2(t+1)$. Hence $\pi(t+1)=L\,\pi(t)$, i.e.\
$\pi(t)=L^{t-s}\pi(s)$, and since $\rho(L)<1$ there are $C>0$ and
$\theta<1$ with $\E\bigl[\|Z(t)\|_2^2\bigr]\le C\theta^{t-s}\|z\|_2^2$. 

By the previous considerations,
$\E\Bigl[\sum_{t\ge s}\|Z(t)\|_2^2\Bigr]<\infty$, so $\sum_{t\ge s}\|Z(t)\|_2^2<\infty$
and $Z(t)\to0$ almost surely. Choosing $z=e_1$ and $z=e_2$, both columns of
$\Phi(t,s)$ tend to zero, so $\Phi(t,s)\to0$ outside a null set $N_s^{(k)}$.
This holds for each fixed $s$, whereas the time $\tau$ is random,
so we consider all starting times. The set
$N=\bigcup_{k=1}^n\bigcup_{s\in\N}N_s^{(k)}$ is a countable union of null
sets, hence $\Prob(N)=0$. Outside $N$, $\Phi(t,s)\to0$ for every $s\in\N$
and every coordinate, in particular for $s=\tau(\omega)$. Therefore,
$v_i(t)\to0$ and $x_i(t)\to q$ almost surely on $G_i$.
\end{proof}

\section{Multi-objective optimizers and hybrid methods}
\label{appendix_B}

Hypervolume (HV) is computed with respect to a fixed reference point,
$(0.05,\,1.0,\,10.0)$, common to all models, so that the values in
Table~\ref{tab:appB} are directly comparable across rows. Spacing measures how
uniformly the points are distributed along the front, with lower values
indicating a more even spread (see \cite{audet2021performance} for the
definitions of both metrics).

In terms of HV, the additive mixture models attain values between $0.446$ and
$0.457$ for both solvers, in line with the quintic model ($0.385$--$0.460$) and
above the affine Heston and Bates models ($0.306$--$0.410$). On the affine and
quintic models MOPSO attains a higher HV than MOEA/D ($0.395$ versus $0.320$ on
Heston, $0.410$ versus $0.306$ on Bates, $0.460$ versus $0.385$ on quintic),
whereas on the mixture models the two solvers are essentially equivalent.

The ranking is reversed for spacing. MOEA/D produces fronts roughly an order of
magnitude more uniform than MOPSO on both Heston ($0.008$ versus $0.087$) and
Bates ($0.005$ versus $0.070$), and remains more uniform, though by a smaller
margin, on the mixture models ($0.030$ versus $0.038$ for CGMY and $0.023$
versus $0.060$ for NIG). This is a direct consequence of its design: by solving
one scalar subproblem per weight vector, MOEA/D imposes the spread of the front.
On the quintic model, MOPSO yields the more uniform front ($0.038$ versus $0.048$).

For a given model, the two solvers have comparable running times, except for
the NIG mixture, where MOPSO is more than twice as fast ($80$ versus
$196$\,s). The quintic model is by far the most expensive, requiring roughly
$11\,600$--$11\,900$\,s, between about $20$ and $150$ times more than the other
models.

Finally, Optuna tuning is important mainly for MOEA/D on the quintic model,
where it repairs an otherwise degenerate front and raises the HV from nearly
zero to $0.443$. For MOPSO, the tuned and default settings perform similarly.

\begin{figure}[!htbp]
\centering
\begin{tikzpicture}[
    node distance = 6mm,
    every node/.style = {font=\small},
    box/.style   = {draw, rounded corners=2pt, align=center, minimum width=4.6cm,
                    inner sep=5pt, fill=white},
    point/.style = {draw, ellipse, align=center, inner sep=2pt, fill=white},
    dec/.style   = {draw, diamond, aspect=2.2, align=center, inner sep=1pt, fill=white},
    lane/.style  = {draw=gray!60, dashed, rounded corners=4pt, inner sep=4pt},
    head/.style  = {font=\small\bfseries, align=center},
    arr/.style   = {-{Stealth[length=2.2mm]}, thick},
]
\node[head, minimum width=4.6cm] (hSO) {Single-objective solvers\\[-1pt]\phantom{X}};
\node[box, below=4mm of hSO] (s1)
  {\textbf{Step 1: SPX $T_1$ calibration}\\
   Fit the $T_1$ parameters\\
   to the SPX $T_1$ smile\\
   by DE};
\node[point, below=of s1] (x0) {Apply NM or LS};
\node[box, below=of x0] (s2)
  {\textbf{Step 2: joint calibration}\\ (SPX $T_2$ + VIX)\\
   Minimize $p=\sum_i c_i f_i$\\
   over the joint-calibration\\
   parameters};
\node[point, below=of s2] (xso) {Step 2 $\to$ optimum};

\node[head, minimum width=4.6cm, right=12mm of hSO] (hMO)
  {Multi-objective solvers\\[-1pt]{\normalfont MOPSO, MOEA/D, LibMOON}};
\node[box, below=4mm of hMO] (m1)
  {Run the solver on $(f_1,f_2,f_3)$\\ $\to$ Pareto front};
\node[box, below=of m1] (m2)
  {Select the knee\\ $x^\star=\arg\min_{\text{front}} p$};
\node[dec, below=of m2] (d) {MOPSO+LS?};
\node[box, below=of d] (m3)
  {Local least squares\\ $x^\star \to x^\star_{\text{ref}}$};
\node[box, below=of m3] (m4)
  {\textbf{Record} $p$, $(f_1,f_2,f_3)$,\\ hypervolume, spacing, time};

\draw[arr] (s1) -- (x0);
\draw[arr] (x0) -- (s2);
\draw[arr] (s2) -- (xso);
\draw[arr] (m1) -- (m2);
\draw[arr] (m2) -- (d);
\draw[arr] (d) -- node[right, font=\footnotesize] {yes} (m3);
\draw[arr] (m3) -- (m4);
\coordinate (rx) at ($(m4.east)+(4mm,0)$);
\draw[arr] (d.east) -- node[above, font=\footnotesize] {no} (d.east -| rx)
           |- (m4.east);
\coordinate (gx) at ($(s1.east)!0.5!(m1.west)$);
\draw[arr, dashed] (xso.east) -- (xso.east -| gx)
      -- node[sloped, above, font=\scriptsize, inner sep=1.5pt] {start from this optimum (LibMOON only)} (gx |- m1.west)
      -- (m1.west);

\begin{scope}[on background layer]
  \node[lane, fit=(hSO)(s1)(s2)(xso)] {};
  \node[lane, fit=(hMO)(m1)(m4)(d)(rx)] {};
\end{scope}
\end{tikzpicture}
\caption{Two-step joint SPX/VIX calibration and front refinement for the
additive NIG mixture.}
\label{alg:calib}
\end{figure}
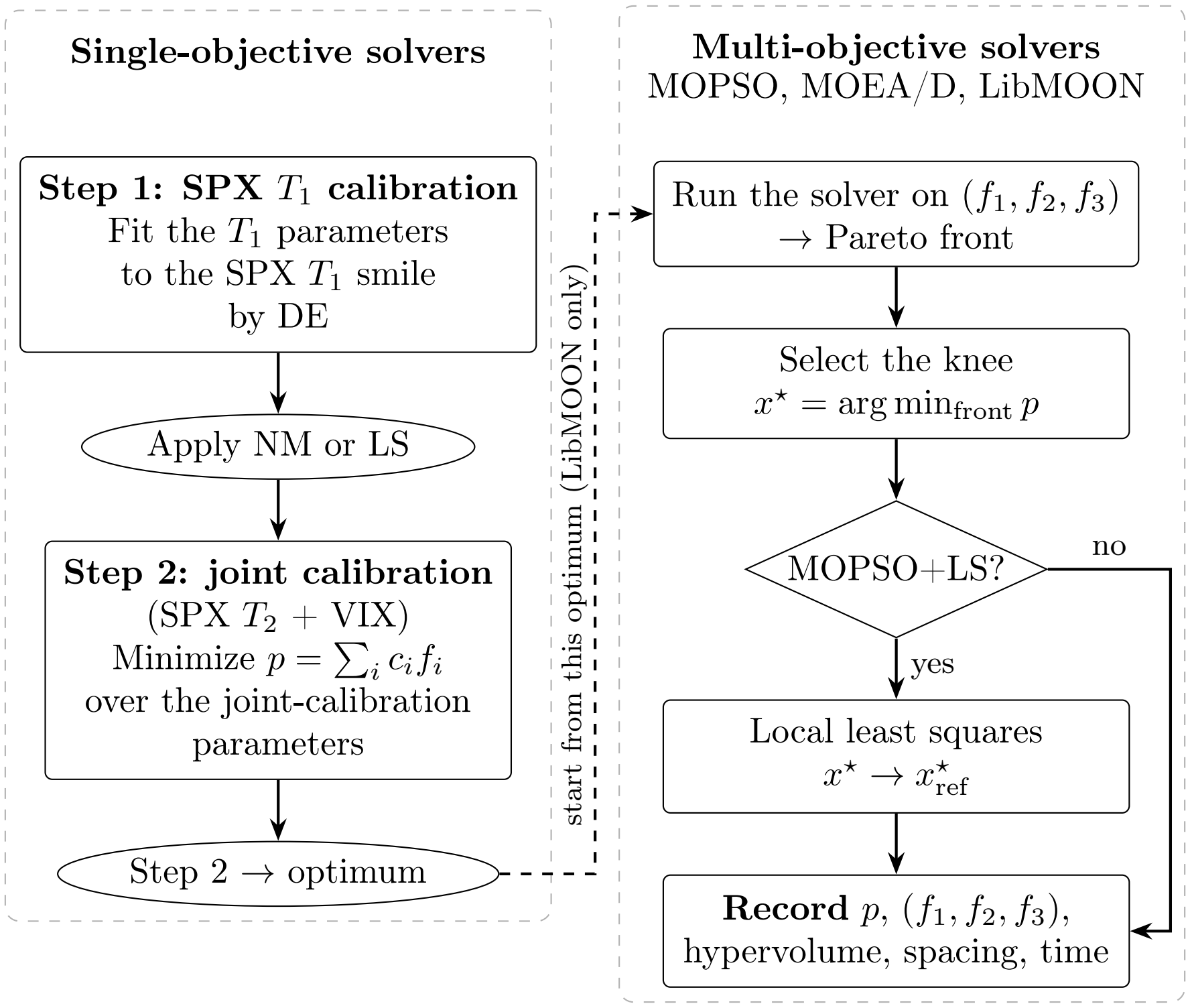

In Figure~\ref{alg:calib}, we report  a sketch of the procedure. 

\begin{remark}
The performance of the gradient-based solver LibMOON depends critically on being started from an already good optimum. In a supplementary 
experiment, we re-ran it from random initial points, keeping $32$
preference vectors. When it is not started from an already good optimum, the front collapses: $p$ reaches
values of order $10$, three orders of magnitude worse than the least-squares
calibration. Far from the optimum, the numerically estimated gradient carries
little information in the multi-dimensional constrained parameter space, and
the method fails to make progress. By contrast, the population-based solvers
MOPSO and MOEA/D, started from random populations, attain HV values between
$0.306$ and $0.457$ on all models for which the metric is reported in Table~\ref{tab:appB}. LibMOON
should therefore be regarded as a {refinement} tool rather than an
{exploration} tool: it is effective only when initialized from a point
already identified by a global search.
\end{remark}

\begin{table}
\centering
\caption{HV, spacing metric and computational times for the multi-objective solvers.}
\begin{tabular}{l l c c r}
    \toprule
    Model & Algorithm & HV & Spacing & $t$\,(s) \\
    \midrule
    \multirow{2}{*}{Heston}
     & MOPSO  & \textbf{0.395} & 0.087 & \textbf{196} \\
     & MOEA/D & 0.320 & \textbf{0.008} & 208 \\
    \midrule
    \multirow{2}{*}{Bates}
     & MOPSO  & \textbf{0.410} & 0.070 & 495 \\
     & MOEA/D & 0.306 & \textbf{0.005} & \textbf{488} \\
    \midrule
    \multirow{2}{*}{quintic OU}
     & MOPSO  & \textbf{0.460} & \textbf{0.038} & 11\,911 \\
     & MOEA/D & 0.385 & 0.048 & \textbf{11\,601} \\
   \midrule
    \multirow{2}{*}{\shortstack[l]{Add.\ CGMY\\ mixture}}
      & MOPSO  & \textbf{0.449} & 0.038 & \textbf{184} \\
      & MOEA/D & \textbf{0.449} & \textbf{0.030} & 207 \\
    \midrule
    \multirow{2}{*}{\shortstack[l]{Add. NIG\\ mixture}}
      & MOPSO  & \textbf{0.457} & 0.060 & \textbf{80} \\
      & MOEA/D & 0.446 & \textbf{0.023} & 196 \\
    \bottomrule
\end{tabular}
    \label{tab:appB}
\end{table}

\section{Calibrating the NIG mixture}
\label{appendix_NIG}
This appendix repeats, for the additive NIG mixture, the analysis carried out for the CGMY
mixture in Section~\ref{sec:mixture_calib}. All calibrations refer to the reference date (28~May~2026) and use
the weighted score $p=\sum_i c_i f_i$ with $c=(1,0.1,0.5)$.

\begin{figure}[!htbp]
  \centering
  \includegraphics[width=\textwidth]{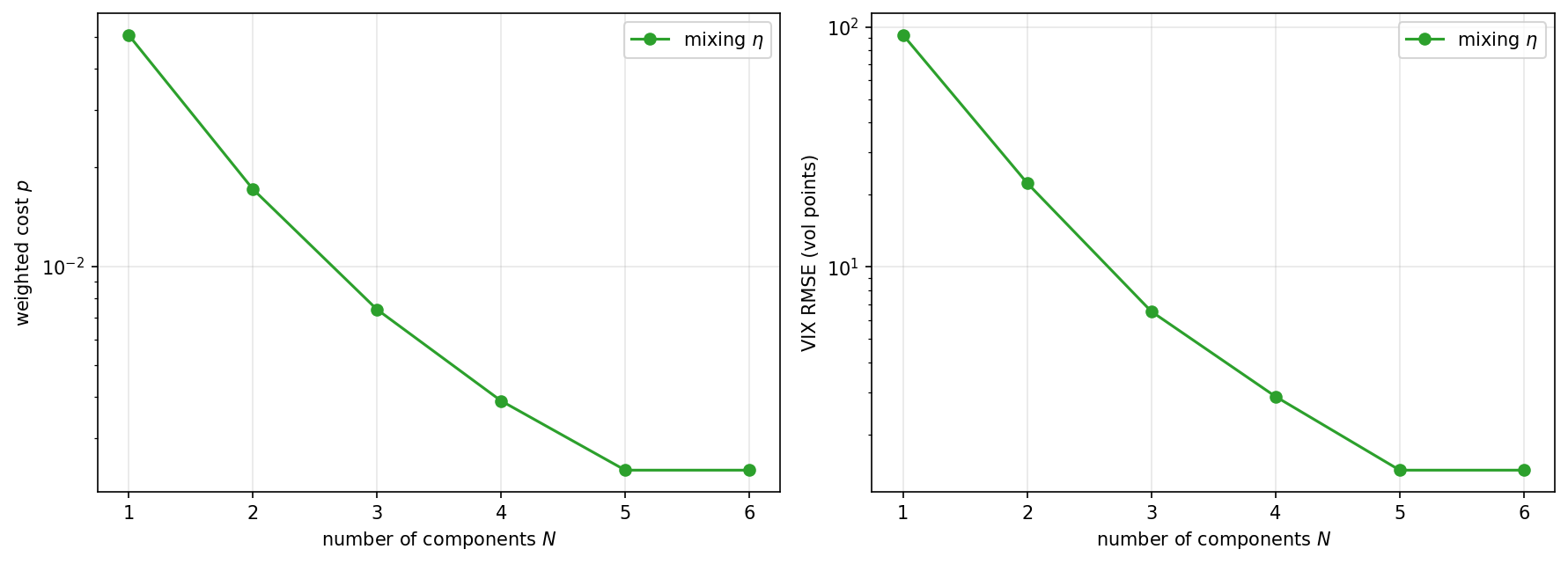}
  \caption{Calibration results over the number of NIG mixture components $N$ for the mixed parameter $\eta$.}
  \label{fig:nig_sweep}
\end{figure}

\begin{figure}[!htbp]
  \centering
  \includegraphics[width=\textwidth]{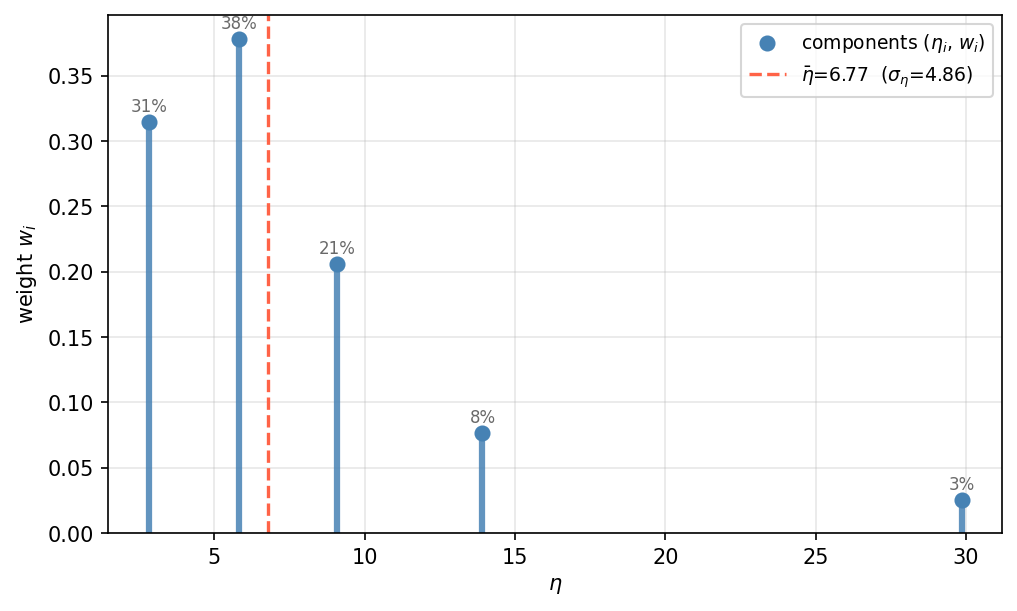}
  \caption{Empirical distribution of the calibrated $\eta$ of the NIG mixture on the reference date
    (28~May~2026).}
  \label{fig:nig_eta_hist}
\end{figure}

Table~\ref{tab:nig_variants} reports the calibration results for the different mixture variants, Table~\ref{tab:nig_sweep} and
Figure~\ref{fig:nig_sweep} the results changing the number of mixture components   $N$,
Table~\ref{tab:nig_hybrid} the
MOPSO+LS hybrid, and Figure~\ref{fig:nig_eta_hist} the calibrated atoms $(\eta_i,w_i)$.
For the NIG mixture, the sixth component receives zero weight and the fit coincides with the one at $N=5$. A different choice of the initial conditions of the least-squares refinement could still yield a slight improvement.

\begin{table}[!htbp]
  \centering\scriptsize
  \setlength{\tabcolsep}{4pt}
  \caption{Calibration performances of the different NIG mixture models on the reference date. $|\Delta F_{\vix}|=|\E^{\Q}[\vix_{T_1}]-F_{\vix}|$ is the calibration error on the VIX future (in VIX points). RMSE in vol points.}
  \label{tab:nig_variants}
  \begin{tabular}{lccccc}
    \toprule
    Variant & \#par & $\RMSEspx$ ($T_1$/$T_2$) & $\RMSEvix$ & $p$ &
    $|\Delta F_{\vix}|$ \\
    \midrule
    Additive ($N=5$, $\eta$)
      & 14 & \textbf{0.10} / \textbf{0.10} & \textbf{1.42} & \textbf{0.0024} & \textbf{0.0000} \\
    Additive ($N=5$, $\eta{+}\kappa$)
      & 18 & \textbf{0.10} / 1.37 & 5.70 & 0.0149 & 0.0001 \\
    Additive ($N=9$, $\eta$, RAnD log-normal)
      & 8  & \textbf{0.10} / \textbf{0.10} & 5.06 & 0.0059 & \textbf{0.0000} \\
    Additive ($N=9$, $\eta$, RAnD Gaussian)
      & 7  & \textbf{0.10} / 0.74 & 43.12 & 0.0348 & 0.0010 \\
    \bottomrule
  \end{tabular}
\end{table}

\begin{table}[!htbp]
  \centering\small
  \caption{NIG $\eta$-mixture calibration results over the number of components $N$. $N=1$ is the no-mixture, single-regime case.}
  \label{tab:nig_sweep}
  \begin{tabular}{ccccccc}
    \toprule
    $N$ & \#par$_{T_2}$ & $p$ & $f_1$ & $f_2$ & $\RMSEspx^{T_2}$ & $\RMSEvix$ \\
    \midrule
    1 & 3  & 0.0506 & \textbf{0.00094} & 0.4967 & \textbf{0.091} & 92.91 \\
    2 & 5  & 0.0172 & 0.00096 & 0.1584 & 0.096 & 22.38 \\
    3 & 7  & 0.0074 & 0.00095 & 0.0641 & 0.093 &  6.52 \\
    4 & 9  & 0.0039 & 0.00095 & 0.0287 & 0.094 &  2.88 \\
    5 & {11} & \textbf{0.0024} & 0.00096 & \textbf{0.0142} & 0.095 & \textbf{1.42} \\
    6 & 13 & \textbf{0.0024} & 0.00096 & \textbf{0.0142} & 0.095 & \textbf{1.42} \\
    \bottomrule
  \end{tabular}
\end{table}

\begin{table}[!htbp]
  \centering\small
  \caption{NIG mixture, weight-guided hybrid: MOPSO followed by preference-weighted least squares from $32$ preferences on the front. Here $f_1$ is the $T_2$ SPX objective of the second calibration step, so the values are not directly comparable with Table~\ref{tab:bench}. HV and spacing are computed on a common front reference for the two rows.}
  \label{tab:nig_hybrid}
  \begin{tabular}{lcccccccr}
    \toprule
    Method & $p$ & $f_1$ & $f_2$ & $f_3$ & front & HV & spacing & evals \\
    \midrule
    MOPSO          & 0.0297 & 0.0100 & 0.1919 & 0.0011 & 22 & 0.00598 & \textbf{0.156} & \textbf{7\,560} \\
    MOPSO\,$+$\,weighted LS & \textbf{0.0024} & \textbf{0.0010} & \textbf{0.0140} & \textbf{0.0000} & 9 & \textbf{0.00758} & 0.312 & 67\,729 \\
    \bottomrule
  \end{tabular}
\end{table}

\section{Calibration on more maturities}
\label{appendix_multimat}
The additive mixture of Section~\ref{sec:mixture} is presented for two SPX maturities and one VIX maturity, but its construction extends to any number of maturities. In this appendix, we calibrate the NIG and CGMY mixtures on three SPX maturities and two VIX maturities on the reference date (28~May~2026), proceeding slice by slice.

Let $T_1<T_2<T_3$ be the three SPX maturities. As in Section~\ref{sec:mixture}, $X_{T_1}$ has characteristic function $\Psi_1(u;a)$ and the increment over $[T_1,T_2]$ is the mixture of $N$ independent components $\Delta X_1^{(i)}$, with parameters $a^{(i)}$ and weights $w_i$, selected by the mixing variable $\vartheta_1$. Over $[T_2,T_3]$, we add a second mixture: a mixing variable $\vartheta_2$, independent of $(X_{T_1},\vartheta_1,\Delta X_1^{(i)})$, with $\Q[\vartheta_2=j]=v_j$, $v_j\ge0$, $\sum_{j=1}^{N}v_j=1$, and independent increments $\Delta X_2^{(j)}$ with parameters $b^{(j)}$ and characteristic function $\Psi^{(j)}_{\Delta,2}(u;b^{(j)})$, each with unit exponential moment. Then
\begin{equation}
X_{T_3}^{(i,j)} = X_{T_1}+\Delta X_1^{(i)}+\Delta X_2^{(j)},\qquad
\Psi_{T_3}(u)=\Psi_1(u;a)\,\sum_{i=1}^{N}w_i\,\Psi^{(i)}_{\Delta}(u;a^{(i)})\,\sum_{j=1}^{N}v_j\,\Psi^{(j)}_{\Delta,2}(u;b^{(j)}).
\label{eq:chf3}
\end{equation}
We extend the filtration of Section~\ref{sec:mixture} with
\[
\mathcal{F}_{T_2}=\sigma(S_0,X_{T_1},X_{T_2},\vartheta_1,\vartheta_2),\qquad
\mathcal{F}_{T_3}=\sigma(S_0,X_{T_1},X_{T_2},X_{T_3},\vartheta_1,\vartheta_2):
\]
the regime of each window is revealed at the beginning of the window. The martingale property follows step by step as in Proposition~\ref{thm:mart}. With $\tau_1=T_2-T_1$ and $\tau_2=T_3-T_2$, the VIX at $T_1$ and at $T_2$ are discrete random variables,
\begin{equation}
\begin{aligned}
\vix_{T_1}&=\sum_{i=1}^{N}\mathbb{I}_{\{\vartheta_1=i\}}\,\theta_i, &\qquad
\theta_i&=100\sqrt{-\tfrac{2}{\tau_1}\E\big[\Delta X_1^{(i)}\big]},\\
\vix_{T_2}&=\sum_{j=1}^{N}\mathbb{I}_{\{\vartheta_2=j\}}\,\theta'_j, &\qquad
\theta'_j&=100\sqrt{-\tfrac{2}{\tau_2}\E\big[\Delta X_2^{(j)}\big]},
\end{aligned}
\label{eq:vix3}
\end{equation}
so that VIX futures and options at both maturities are priced by the weighted sums \eqref{eq:vixmix}, with weights $w_i$ at $T_1$ and $v_j$ at $T_2$. SPX options at $T_3$ are priced by the Lewis formula \eqref{eq:lewis} with \eqref{eq:chf3}.

For both mixtures, we keep the specification of Section~\ref{sec:mixture}: $X_{T_1}$ has parameters $(\sigma_1,\kappa_1,\eta_1)$, and over $[T_1,T_2]$ the components share $(\sigma_2,\kappa_2)$ and have $\eta_2^{(i)}$. Over $[T_2,T_3]$ they share $(\sigma_3,\kappa_3)$ and have $\eta_3^{(j)}$ with $N=5$ in both windows. The model has $3+11+11=25$ parameters.

The structure of \eqref{eq:chf3}--\eqref{eq:vix3} extends the slice-by-slice calibration of Section~\ref{sec:algos}: once the previous windows are fixed, the parameters of each window affect only the SPX maturity at its end and the VIX maturity at its start. We therefore calibrate in three steps. Each step minimizes the weighted single-objective score with $c=(1,0.1,0.5)$ through the DE+LS of Section~\ref{sec:algos}. The first step fits the three parameters $(\sigma_1,\kappa_1,\eta_1)$ to the SPX options with maturity $T_1$. The second step fixes $X_{T_1}$ and fits the eleven parameters $(\sigma_2,\kappa_2,\eta_2^{(i)},w_i)$ jointly to the SPX options with maturity $T_2$ and to the VIX options and future with maturity $T_1$. This step coincides with the second step of the two-maturity calibration. The third step fixes $X_{T_1}$ and the first mixture, and fits the eleven parameters $(\sigma_3,\kappa_3,\eta_3^{(j)},v_j)$ to the SPX options with maturity $T_3$ and to the VIX options and future with maturity $T_2$. Here the least-squares refinement is also started from the calibrated parameters of the second window. Since no step involves more than eleven parameters, the computational cost grows linearly with the number of maturities.

The SPX maturities we consider are 18~June, 17~July and 21~August~2026 ($T_1=0.0575$, $T_2=0.1370$, $T_3=0.2329$ years) and the VIX maturities are 17~June and 22~July~2026. As in Section~\ref{sec:setup}, we identify the VIX maturities with $T_1$ and $T_2$. The options are filtered as in Table~\ref{tab:data}: we use 287, 440 and 539 SPX options and 26 and 35 VIX options. The VIX futures prices from put--call parity are $18.61$ and $20.58$.

\begin{figure}[!htbp]
  \centering
  \makebox[\textwidth][c]{\includegraphics[width=\figwide]{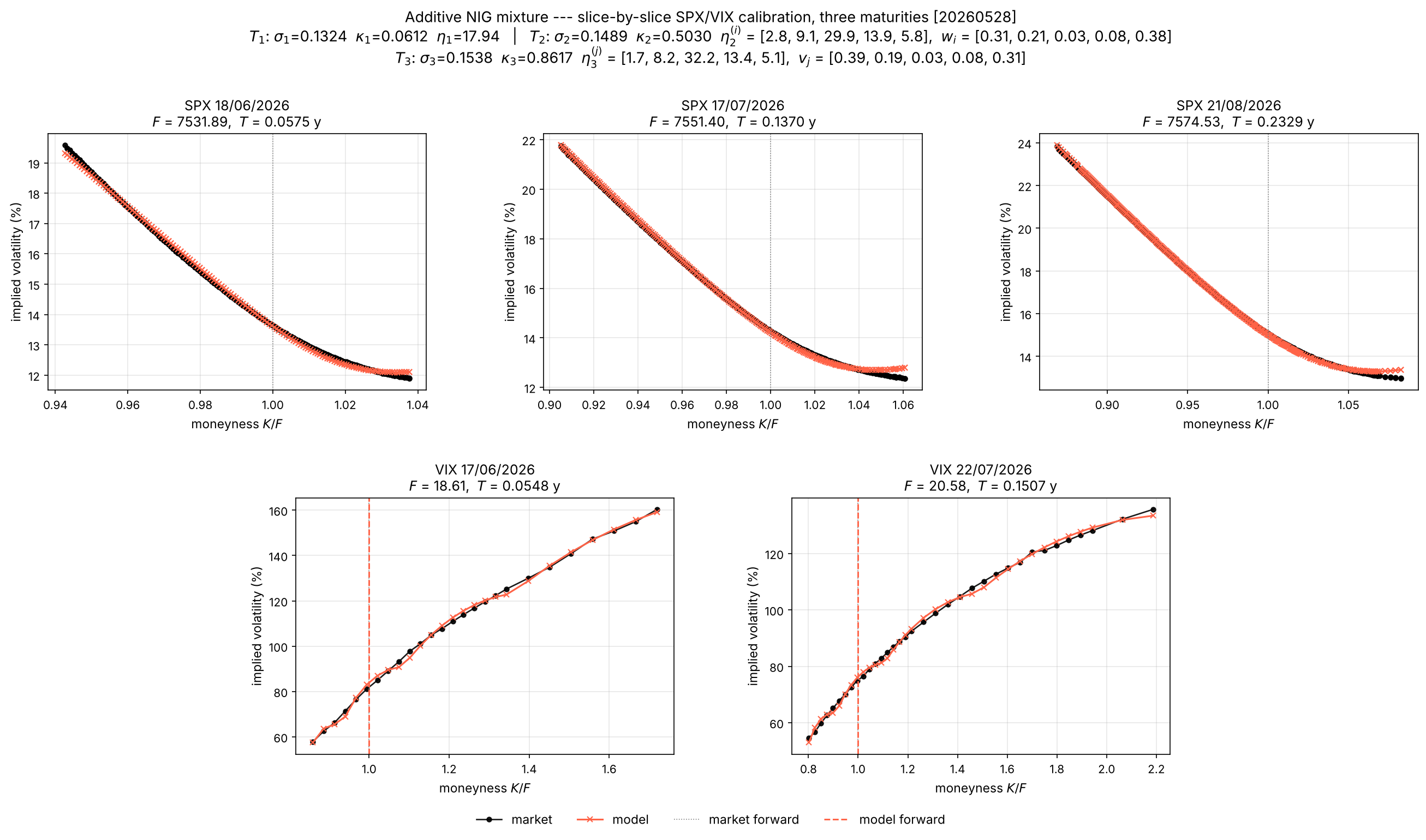}}\\[4pt]
  \makebox[\textwidth][c]{\includegraphics[width=\figwide]{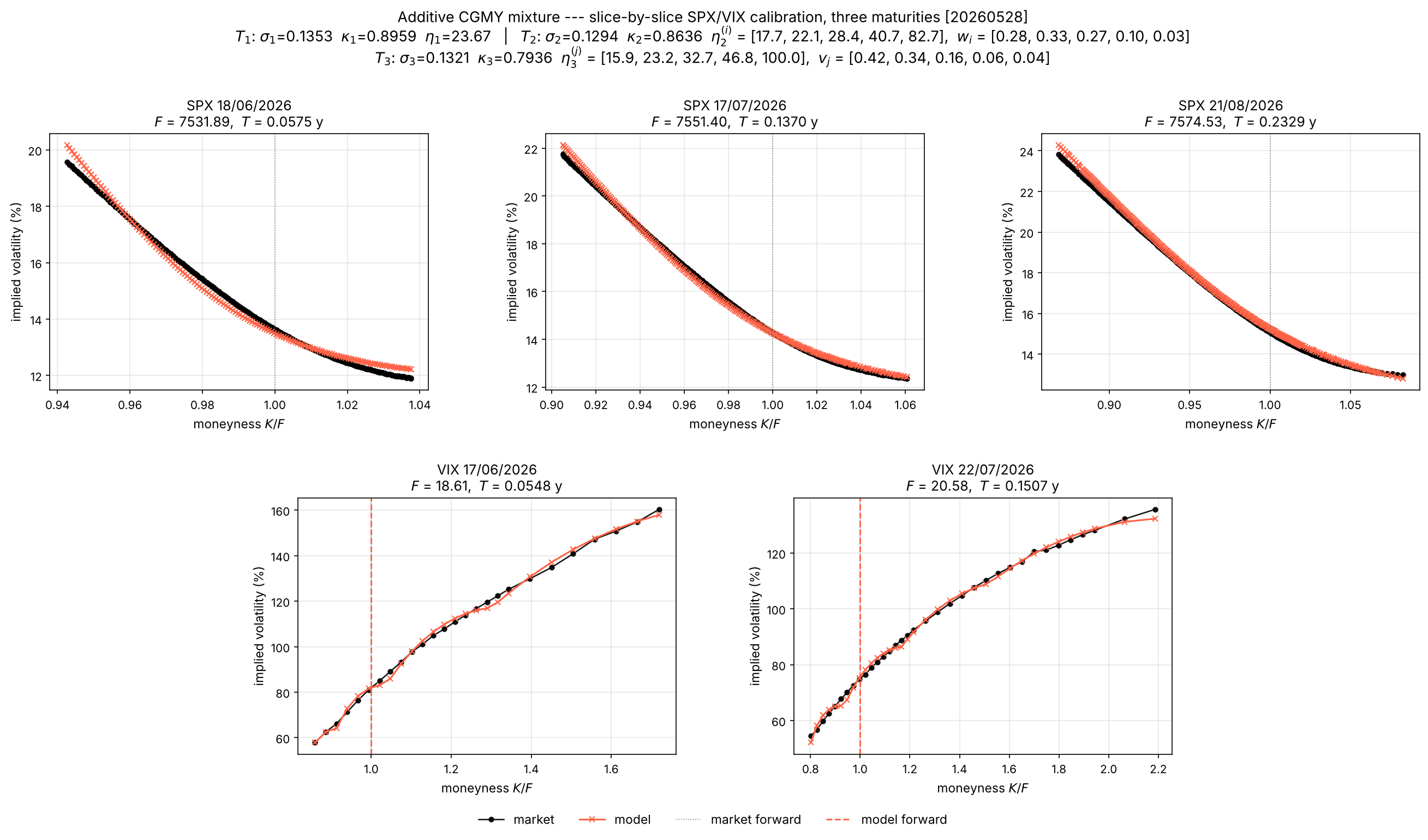}}
  \caption{Additive $\eta$-mixtures ($N=5$ in each window), slice-by-slice fit on 28~May~2026: fitted SPX ($T_1,T_2,T_3$) and VIX ($T_1,T_2$) smiles for the NIG mixture on the top and the CGMY mixture on the bottom (black: market; red: model).}
  \label{fig:multimat}
\end{figure}

Table~\ref{tab:multimat} reports the RMSE on the five smiles, the error on the two VIX futures and the computational cost, and Figure~\ref{fig:multimat} the fitted smiles. Both mixtures fit the three SPX smiles and the two VIX smiles jointly, and the first two slices reproduce the two-maturity results of Table~\ref{tab:crossmodel}. Adding the third slice does not degrade the fit: the VIX RMSE at $T_2$ is $1.26$ vol points for the NIG mixture and $1.40$ for the CGMY mixture, slightly below the corresponding values at $T_1$, and the futures at both VIX maturities are matched. The calibrated atoms of the two windows are close for both models. For the NIG mixture, the $\eta_3^{(j)}$ and $v_j$ reproduce the $\eta_2^{(i)}$ and $w_i$ up to small changes, while the shared parameters move from $(\sigma_2,\kappa_2)=(0.149,0.503)$ to $(\sigma_3,\kappa_3)=(0.154,0.862)$. For the CGMY mixture, most of the weight stays on the three lowest atoms in both windows, with a light tail of large $\eta$, and the shared parameters move from $(0.129,0.864)$ to $(0.132,0.794)$. We believe it is worth noting that the mixture structure identified on the first window persists on the second one, with no constraint linking the two windows in the calibration. For comparison, Table~\ref{tab:multimat} also reports the quintic OU model calibrated jointly on the same five slices, since its single parameter vector does not allow a slice-by-slice decomposition. It matches the two VIX futures, but its RMSE is $0.58$--$0.69$ vol points on the SPX smiles and $9.01$ and $6.39$ on the VIX smiles, and its calibration takes $26{,}958$ seconds on the same machine, about $16$ times the NIG mixture and $10$ times the CGMY mixture.

\begin{table}[!htbp]
  \centering\scriptsize
  \setlength{\tabcolsep}{4pt}
  \caption{Slice-by-slice calibration on three SPX and two VIX maturities, 28~May~2026 (DE+LS in each slice). The quintic OU is calibrated jointly on the five slices, so only its total time is reported.}
  \label{tab:multimat}
  \begin{tabular}{lccccc}
    \toprule
    Model & $\RMSEspx$ ($T_1$/$T_2$/$T_3$) & $\RMSEvix$ ($T_1$/$T_2$) & $|\Delta F_{\vix}|$ ($T_1$/$T_2$) & cost (s) per slice & total (s) \\
    \midrule
    Add.\ NIG mixture  & 0.10 / 0.09 / 0.07 & 1.42 / 1.26 & 0.0000 / 0.0000 & 34 / 642 / 997 & 1675 \\
    Add.\ CGMY mixture & 0.25 / 0.16 / 0.20 & 1.65 / 1.40 & 0.0000 / 0.0000 & 50 / 1085 / 1458 & 2596 \\
    quintic OU (joint) & 0.69 / 0.58 / 0.60 & 9.01 / 6.39 & 0.0001 / 0.0000 & --- & 26958 \\
    \bottomrule
  \end{tabular}
\end{table}

We repeat the three-maturity calibration on the six July dates of Section~\ref{sec:robustness} (10--17~July~2026), with SPX maturities 21~August, 18~September and 16~October~2026 and VIX maturities 19~August and 16~September~2026. Each date is calibrated independently, with the same DE+LS settings as above, and no date is started from the previous one. For comparison, we also calibrate the quintic OU model jointly on the five slices of each date.

Table~\ref{tab:multimat_july} reports the results for the two mixtures. The fit is stable across the six dates: for the NIG mixture, $\RMSEvix=1.40\pm0.10$ at $T_1$ and $1.26\pm0.03$ at $T_2$, the SPX RMSE is at most $0.13$ vol points on all three smiles, and $p=0.0023\pm0.0001$. The CGMY mixture gives $\RMSEvix=1.42\pm0.08$ and $1.26\pm0.04$. The VIX futures are matched on every date. The weighted mean of the calibrated $\eta$ in each window, $\bar\eta_2$ and $\bar\eta_3$, has a coefficient of variation below $13\%$ across the six days for both mixtures, so the regime structure of both windows is stable over time. Table~\ref{tab:multimat_july_q} reports the quintic OU on the same dates. Its parameters are stable across dates, but its VIX RMSE is $8.4\pm0.3$ vol points at $T_1$ and $12.4\pm1.1$ at $T_2$, between six and ten times that of the mixtures, and its weighted cost is $p=0.0124\pm0.0006$.

\begin{table}[!htbp]
  \centering\scriptsize
  \setlength{\tabcolsep}{4pt}
  \caption{Slice-by-slice calibration on three SPX and two VIX maturities, six July dates, each calibrated independently (DE+LS in each slice). $\bar\eta_2$, $\bar\eta_3$: weighted mean of the calibrated $\eta$ over $[T_1,T_2]$ and $[T_2,T_3]$. CV is the coefficient of variation and RMSE in vol points.}
  \label{tab:multimat_july}
  \begin{tabular}{lcccccccc}
    \toprule
    Date & $\RMSEspx^{T_1}$ & $\RMSEspx^{T_2}$ & $\RMSEspx^{T_3}$ & $\RMSEvix^{T_1}$ & $\RMSEvix^{T_2}$ & $\bar\eta_2$ & $\bar\eta_3$ & $p$ \\
    \midrule
    \multicolumn{9}{l}{\emph{Additive NIG mixture}} \\
    \midrule
    10/07 & 0.07 & 0.09 & 0.13 & 1.26 & 1.26 & 10.8 & 12.8 & 0.0023 \\
    13/07 & 0.06 & 0.07 & 0.11 & 1.35 & 1.25 & 10.6 & 12.2 & 0.0022 \\
    14/07 & 0.05 & 0.07 & 0.12 & 1.56 & 1.27 & 12.1 & 13.1 & 0.0023 \\
    15/07 & 0.04 & 0.09 & 0.11 & 1.40 & 1.22 & 11.3 & 13.6 & 0.0022 \\
    16/07 & 0.04 & 0.12 & 0.11 & 1.34 & 1.29 & 10.9 & 15.1 & 0.0023 \\
    17/07 & 0.03 & 0.09 & 0.12 & 1.47 & 1.29 & 14.2 & 12.9 & 0.0023 \\
    \midrule
    mean & 0.05 & 0.09 & 0.12 & 1.40 & 1.26 & 11.6 & 13.3 & 0.0023 \\
    std  & 0.01 & 0.02 & 0.01 & 0.10 & 0.03 & 1.4 & 1.0 & 0.0001 \\
    CV   & 27\% & 21\% & 7\% & 8\% & 2\% & 12\% & 8\% & 3\% \\
    \midrule
    \multicolumn{9}{l}{\emph{Additive CGMY mixture}} \\
    \midrule
    10/07 & 0.24 & 0.16 & 0.09 & 1.35 & 1.23 & 15.7 & 17.5 & 0.0030 \\
    13/07 & 0.28 & 0.18 & 0.09 & 1.39 & 1.23 & 16.3 & 19.1 & 0.0032 \\
    14/07 & 0.36 & 0.22 & 0.10 & 1.56 & 1.29 & 18.1 & 18.9 & 0.0039 \\
    15/07 & 0.34 & 0.22 & 0.10 & 1.40 & 1.22 & 16.9 & 18.8 & 0.0036 \\
    16/07 & 0.33 & 0.23 & 0.12 & 1.34 & 1.31 & 16.2 & 18.3 & 0.0037 \\
    17/07 & 0.45 & 0.25 & 0.13 & 1.47 & 1.29 & 19.3 & 17.5 & 0.0044 \\
    \midrule
    mean & 0.33 & 0.21 & 0.10 & 1.42 & 1.26 & 17.1 & 18.3 & 0.0036 \\
    std  & 0.07 & 0.03 & 0.02 & 0.08 & 0.04 & 1.4 & 0.7 & 0.0005 \\
    CV   & 22\% & 16\% & 18\% & 6\% & 3\% & 8\% & 4\% & 14\% \\
    \bottomrule
  \end{tabular}
\end{table}

\begin{table}[!htbp]
  \centering\scriptsize
  \setlength{\tabcolsep}{3pt}
  \caption{The quintic OU model calibrated jointly on three SPX and two VIX maturities, same six July dates and contracts as Table~\ref{tab:multimat_july}, each date calibrated independently with $N=50{,}000$ Monte Carlo paths and fixed seed. CV is the coefficient of variation and RMSE in vol points.}
  \label{tab:multimat_july_q}
  \begin{tabular}{lccccccccccc}
    \toprule
    Date & $\alpha_0$ & $\alpha_1$ & $\alpha_5$ & $\rho$ & $H$ & $\RMSEspx^{T_1}$ & $\RMSEspx^{T_2}$ & $\RMSEspx^{T_3}$ & $\RMSEvix^{T_1}$ & $\RMSEvix^{T_2}$ & $p$ \\
    \midrule
    10/07 & 0.762 & 0.721 & 0.239 & $-0.762$ & $+0.130$ & 0.189 & 0.231 & 0.308 & 7.85 & 11.30 & 0.0116 \\
    13/07 & 0.743 & 0.670 & 0.244 & $-0.798$ & $+0.139$ & 0.194 & 0.258 & 0.297 & 8.35 & 11.63 & 0.0121 \\
    14/07 & 0.701 & 0.713 & 0.275 & $-0.827$ & $+0.152$ & 0.197 & 0.255 & 0.298 & 8.32 & 11.63 & 0.0121 \\
    15/07 & 0.901 & 0.947 & 0.282 & $-0.802$ & $+0.133$ & 0.184 & 0.272 & 0.283 & 8.67 & 13.02 & 0.0127 \\
    16/07 & 0.792 & 0.792 & 0.206 & $-0.795$ & $+0.120$ & 0.187 & 0.284 & 0.305 & 8.50 & 14.08 & 0.0134 \\
    17/07 & 0.695 & 1.000 & 0.294 & $-0.810$ & $+0.144$ & 0.176 & 0.266 & 0.282 & 8.68 & 12.86 & 0.0127 \\
    \midrule
    mean & 0.765 & 0.807 & 0.257 & $-0.799$ & $+0.136$ & 0.188 & 0.261 & 0.295 & 8.39 & 12.42 & 0.0124 \\
    std & 0.076 & 0.136 & 0.033 & $0.021$ & $0.011$ & 0.008 & 0.018 & 0.011 & 0.31 & 1.08 & 0.0006 \\
    CV & 10\% & 17\% & 13\% & 3\% & 8\% & 4\% & 7\% & 4\% & 4\% & 9\% & 5\% \\
    \bottomrule
  \end{tabular}
\end{table}

\section{Parametric laws for the mixing variable}
\label{appendix_parametric}
In this appendix,
 we replace the non-parametric law of $\eta_2$ with a parametric one, discretized by Gaussian
quadrature \citep{zaugg2025volatility,Grzelak2026}: the atoms $\eta_2^{(i)}$ and the weights $w_i$ are the
nodes and weights of an $N$-point rule \citep{GolubWelsch1969}, and we calibrate only the
parameters of the law together with the shared $\sigma_2,\kappa_2$. Data, objective and
procedure (DE+LS) are those of Table~\ref{tab:mix_variants}. We test the Gaussian,
shifted log-normal, shifted gamma, shifted inverse Gaussian and beta laws, the Johnson $S_B$
and $S_U$ laws \citep{Johnson1949}, the generalized beta laws of the first and second kind
\citep{McDonald1984}, and a two-component log-normal law with a common shift,
\begin{equation}\label{eq:twolognormal}
  \eta_2=\eta_0+\exp\big(m_j+s_jZ\big)\ \text{with probability }\varpi_j,\quad j=1,2,\qquad Z\sim\mathcal N(0,1),
\end{equation}
discretized with $N$ Gauss--Hermite nodes per component (11 parameters). We use Gauss--Hermite,
generalized Gauss--Laguerre and Gauss--Jacobi rules, and for the inverse Gaussian law the
discretized Stieltjes procedure \citep{Gautschi2004}, with $N\in\{3,5,9,15,25\}$.

\begin{figure}[!htbp]
  \centering
  \makebox[\textwidth][c]{\includegraphics[width=\figwide]{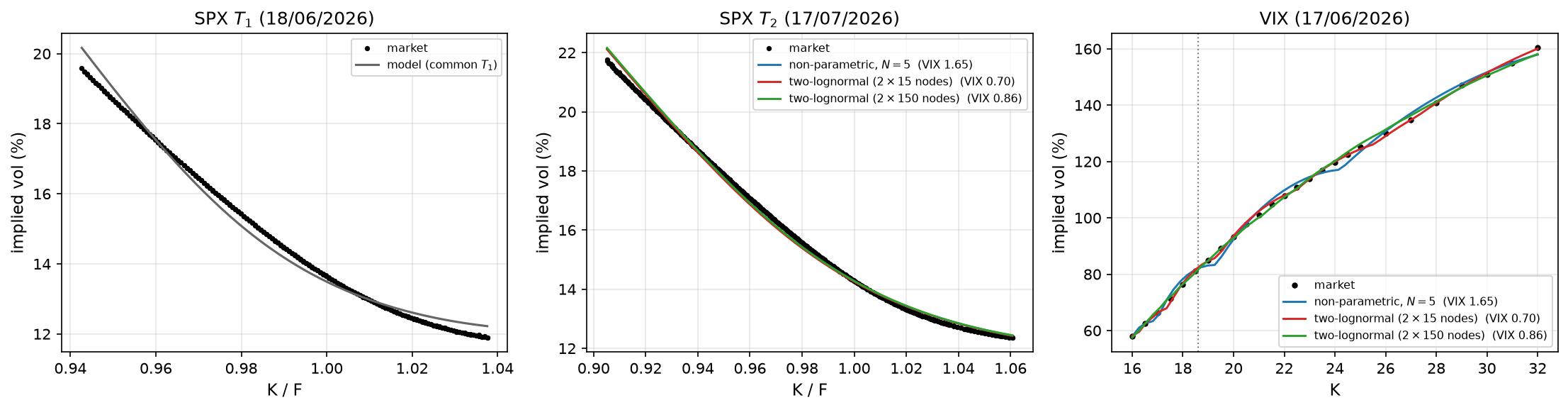}}
  \caption{CGMY mixture: non-parametric mixture ($N=5$) and two-component
  log-normal law \eqref{eq:twolognormal} with $15$ and $150$ nodes per component.}
  \label{fig:param_smiles_cgmy}
\end{figure}

\begin{figure}[!htbp]
  \centering
  \includegraphics[width=\textwidth]{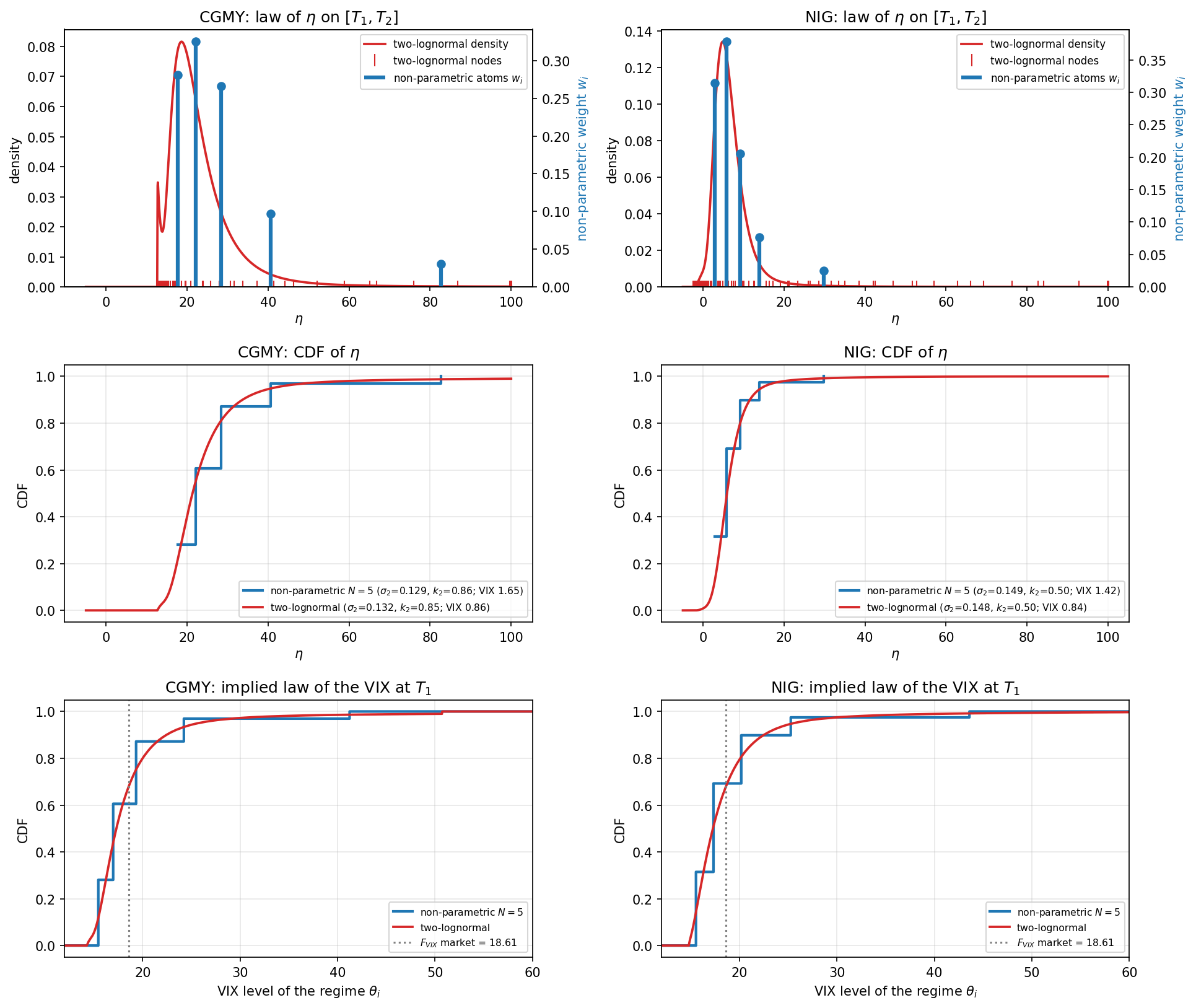}
  \caption{Calibrated laws of $\eta_2$, CGMY (left) and NIG (right): non-parametric mixture
  ($N=5$) and two-component log-normal law \eqref{eq:twolognormal} ($150$ nodes per component).
  Density (top) and cumulative distribution function (middle) of $\eta_2$, cumulative
  distribution function of the VIX level $\theta$ of the regimes (bottom).}
  \label{fig:param_eta_laws}
\end{figure}

Table~\ref{tab:param_laws} reports the best $N$ for each law. The two-component law
\eqref{eq:twolognormal} attains the lowest $p$ for both models, below the non-parametric
mixture with three fewer parameters. For unimodal laws the VIX fit stabilizes beyond about nine
nodes (log-normal: $5.04$, $4.54$, $4.67$ with $9$, $15$, $25$ nodes), so the accuracy is set by
the shape of the law rather than by $N$. Since the VIX price $\sum_i w_i(\theta_i-K)^+$ has a
kink at each atom, more nodes give a smoother VIX smile: calibrating \eqref{eq:twolognormal}
with $150$ nodes per component gives $\RMSEvix=0.86$ and $p=0.0030$ (CGMY), $0.84$ and $0.0018$
(NIG), with a smooth VIX smile (Figure~\ref{fig:param_smiles_cgmy}). The calibrated law is
close to the non-parametric one (Figure~\ref{fig:param_eta_laws}): same shared parameters,
similar mean and dispersion of $\eta_2$, and a heavier-tailed second component that carries the
light far-right regime of the non-parametric mixture.

On the July panel of Section~\ref{sec:robustness}, we calibrate \eqref{eq:twolognormal} with
$150$ nodes per component by LS, starting from the $15$-node DE+LS solutions of the same date and
of 10, 14 and 16~July, and keep the lowest $p$ (Table~\ref{tab:param_multidate}). The VIX error
is $0.43\pm0.11$ vol points for CGMY ($1.42\pm0.08$ for the non-parametric mixture,
in Table~\ref{tab:multidate}) and $0.45\pm0.12$ for NIG, with stable parameters (CGMY:
$\sigma_2=0.142\pm0.002$, $\kappa_2=0.73\pm0.01$, $\varpi_1=0.82\pm0.01$, in Table~\ref{tab:param_multidate_par}).

\begin{table}[!htbp]
  \centering\scriptsize
  \setlength{\tabcolsep}{4pt}
  \caption{Two-component log-normal law \eqref{eq:twolognormal}, $150$ nodes per component, on the six July dates, each calibrated by LS from the $15$-node DE+LS solutions.}
  \label{tab:param_multidate}
  \begin{tabular}{lcccc}
    \toprule
    Date & $\RMSEspx^{T_2}$ & $\RMSEvix$ & $p$ & $\bar\eta$ \\
    \midrule
    \multicolumn{5}{l}{\emph{Additive NIG mixture}} \\
    \midrule
    10/07 & 0.09 & 0.43 & 0.0012 & 11.0 \\
    13/07 & 0.07 & 0.55 & 0.0012 & 10.6 \\
    14/07 & 0.07 & 0.61 & 0.0012 & 12.3 \\
    15/07 & 0.09 & 0.48 & 0.0012 & 11.3 \\
    16/07 & 0.12 & 0.33 & 0.0012 & 11.0 \\
    17/07 & 0.08 & 0.32 & 0.0009 & 14.3 \\
    \midrule
    mean & 0.09 & 0.45 & 0.0012 & 11.7 \\
    std  & 0.02 & 0.12 & 0.0001 & 1.4 \\
    CV   & 21\% & 26\% & 9\% & 12\% \\
    \midrule
    \multicolumn{5}{l}{\emph{Additive CGMY mixture}} \\
    \midrule
    10/07 & 0.16 & 0.39 & 0.0024 & 16.1 \\
    13/07 & 0.18 & 0.50 & 0.0028 & 15.5 \\
    14/07 & 0.22 & 0.58 & 0.0036 & 16.6 \\
    15/07 & 0.22 & 0.41 & 0.0033 & 16.8 \\
    16/07 & 0.23 & 0.26 & 0.0031 & 16.4 \\
    17/07 & 0.25 & 0.42 & 0.0041 & 17.5 \\
    \midrule
    mean & 0.21 & 0.43 & 0.0032 & 16.5 \\
    std  & 0.03 & 0.11 & 0.0006 & 0.7 \\
    CV   & 16\% & 25\% & 18\% & 4\% \\
    \bottomrule
  \end{tabular}
\end{table}

\begin{table}[!htbp]
  \centering\scriptsize
  \setlength{\tabcolsep}{4pt}
  \caption{Calibrated parameters of the two-component log-normal law \eqref{eq:twolognormal} ($150$ nodes per component), same six July dates as Table~\ref{tab:param_multidate}.}
  \label{tab:param_multidate_par}
  \begin{tabular}{lcccccccc}
    \toprule
    Date & $\sigma_2$ & $\kappa_2$ & $\eta_0$ & $\varpi_1$ & $m_1$ & $s_1$ & $m_2$ & $s_2$ \\
    \midrule
    \multicolumn{9}{l}{\emph{Additive NIG mixture}} \\
    \midrule
    10/07 & 0.130 & 0.50 & 1.71 & 0.83 & 1.99 & 0.51 & 2.00 & 1.19 \\
    13/07 & 0.131 & 0.50 & 1.58 & 0.84 & 1.95 & 0.52 & 1.95 & 1.21 \\
    14/07 & 0.127 & 0.50 & 3.02 & 0.80 & 1.94 & 0.53 & 2.05 & 1.15 \\
    15/07 & 0.128 & 0.50 & 1.66 & 0.82 & 2.03 & 0.47 & 2.15 & 1.09 \\
    16/07 & 0.128 & 0.50 & 2.07 & 0.82 & 1.94 & 0.50 & 2.10 & 1.07 \\
    17/07 & 0.123 & 0.51 & 5.63 & 0.89 & 1.78 & 0.68 & 2.15 & 1.43 \\
    \midrule
    mean & 0.128 & 0.50 & 2.61 & 0.83 & 1.94 & 0.53 & 2.07 & 1.19 \\
    std  & 0.003 & 0.00 & 1.57 & 0.03 & 0.08 & 0.07 & 0.08 & 0.13 \\
    CV   & 2\% & 1\% & 60\% & 4\% & 4\% & 14\% & 4\% & 11\% \\
    \midrule
    \multicolumn{9}{l}{\emph{Additive CGMY mixture}} \\
    \midrule
    10/07 & 0.143 & 0.74 & 6.44 & 0.83 & 1.98 & 0.65 & 1.08 & 2.08 \\
    13/07 & 0.144 & 0.74 & 6.16 & 0.84 & 1.95 & 0.65 & 0.97 & 2.13 \\
    14/07 & 0.142 & 0.73 & 7.17 & 0.82 & 1.92 & 0.69 & 1.03 & 2.09 \\
    15/07 & 0.140 & 0.74 & 7.49 & 0.82 & 1.95 & 0.67 & 0.67 & 2.32 \\
    16/07 & 0.140 & 0.74 & 7.14 & 0.82 & 1.93 & 0.66 & 1.21 & 1.89 \\
    17/07 & 0.142 & 0.72 & 8.08 & 0.82 & 1.89 & 0.71 & 1.05 & 2.13 \\
    \midrule
    mean & 0.142 & 0.73 & 7.08 & 0.82 & 1.94 & 0.67 & 1.00 & 2.10 \\
    std  & 0.002 & 0.01 & 0.70 & 0.01 & 0.03 & 0.02 & 0.18 & 0.14 \\
    CV   & 1\% & 1\% & 10\% & 1\% & 1\% & 3\% & 18\% & 7\% \\
    \bottomrule
  \end{tabular}
\end{table}

\begin{table}[!htbp]
  \centering\scriptsize
  \setlength{\tabcolsep}{3pt}
  \caption{Calibration results when considering parametric laws for $\eta_2$, on 28~May~2026.}
  \label{tab:param_laws}
  \begin{tabular}{lc cccc cccc}
    \toprule
    & & \multicolumn{4}{c}{CGMY} & \multicolumn{4}{c}{NIG}\\
    \cmidrule(lr){3-6}\cmidrule(lr){7-10}
    Law for $\eta_2$ & \#par & $N$ & $\RMSEspx^{T_2}$ & $\RMSEvix$ & $p$
                             & $N$ & $\RMSEspx^{T_2}$ & $\RMSEvix$ & $p$ \\
    \midrule
    Non-parametric & 14 & 5 & 0.16 & 1.65 & 0.0037 & 5 & 0.09 & 1.42 & 0.0024 \\
    Two-component log-normal & 11 & 2$\times$15 & 0.16 & \textbf{0.70} & \textbf{0.0028} & 2$\times$15 & 0.10 & \textbf{0.83} & \textbf{0.0018} \\
    Johnson $S_U$ & 9 & 15 & 0.23 & 1.96 & 0.0044 & 25 & 0.11 & 2.34 & 0.0034 \\
    Generalized beta, 2nd kind & 10 & 9 & 0.16 & 2.17 & 0.0042 & 25 & 0.11 & 2.29 & 0.0033 \\
    Shifted log-normal & 8 & 25 & 0.21 & 4.67 & 0.0068 & 25 & 0.12 & 4.86 & 0.0057 \\
    Shifted inv.\ Gaussian & 8 & 25 & 0.19 & 5.24 & 0.0072 & 15 & 0.12 & 5.42 & 0.0061 \\
    Johnson $S_B$ & 9 & 9 & 0.21 & 5.43 & 0.0076 & 9 & 0.10 & 5.33 & 0.0062 \\
    Generalized beta, 1st kind & 10 & 9 & 0.24 & 6.14 & 0.0080 & 9 & 0.10 & 6.10 & 0.0066 \\
    Shifted gamma & 8 & 15 & 0.18 & 10.81 & 0.0091 & 25 & 0.11 & 7.14 & 0.0078 \\
    Beta & 9 & 5 & 0.28 & 11.18 & 0.0099 & 25 & 0.11 & 8.28 & 0.0082 \\
    Gaussian & 7 & 9 & 1.01 & 5.06 & 0.0125 & 9 & 1.09 & 5.37 & 0.0131 \\
    \bottomrule
  \end{tabular}
\end{table}

Overall, a parametric law for $\eta_2$ with a large number of nodes attains a fit similar to
or better than the non-parametric mixture, with a smoother VIX smile. The calibrated law,
however, is the same as the non-parametric one for all practical purposes
(Figure~\ref{fig:param_eta_laws}), while the computational cost grows with the number of nodes.

\bibliographystyle{apalike}   %

\bibliography{bibliography}

\end{document}